\documentclass[a4paper,USenglish,cleveref, autoref, thm-restate]{lipics-v2021}

\pdfoutput=1 %
\hideLIPIcs  %

\title{The $k$-Hop Relative Neighborhood Graph}

\author{Kevin Buchin}{Department of Computer Science, TU Dortmund University, Germany \and \url{https://ae.cs.tu-dortmund.de/team/buchin/}}{kevin.buchin@tu-dortmund.de}{https://orcid.org/0000-0002-3022-7877}{}%
\author{Panos Giannopoulos}
{City St. George's, University of London, UK \and \url{https://www.citystgeorges.ac.uk/about/people/academics/panos-giannopoulos}}
{panos.giannopoulos@city.ac.uk}
{https://orcid.org/0000-0002-6261-1961}{}
\author{Joachim Gudmundsson}{University of Sydney, Australia}{joachim.gudmundsson@sydney.edu.au}{https://orcid.org/0000-0002-6778-7990}{}
\author{Antonia Kalb}{Department of Computer Science, TU Dortmund University, Germany}{antonia.kalb@tu-dortmund.de}{https://orcid.org/0009-0009-0895-8153}{}
\author{Kristin Knorr}{Department of Computer Science, Freie Universität Berlin, Germany}{kristin.knorr@fu-berlin.de}{https://orcid.org/0000-0003-4239-424X}{}
\author{Mark Joachim Krallmann}{Department of Computer Science, TU Dortmund University, Germany}{joachim.krallmann@tu-dortmund.de}{https://orcid.org/0009-0003-8927-4082}{Funded by the Deutsche Forschungsgemeinschaft (DFG, German Research Foundation) - 550797858}
\authorrunning{Buchin, Giannopoulos, Gudmundsson, Kalb, Knorr, Krallmann}

\Copyright{Kevin Buchin, Panos Giannopoulos, Joachim Gudmundsson, Antonia Kalb, Kristin Knorr, and\linebreak Mark Joachim Krallmann} %



\category{} %

\relatedversion{} %

\acknowledgements{We are grateful to Morteza Saghafian, who proposed the problem studied in this paper.
This work was initiated at the 21st \emph{European Research Week on Geometric Graphs} (GGWeek 2026), and we thank the organizers at Utrecht University.}

\nolinenumbers %

\Crefname{observation}{Observation}{Observations}

\newtheoremstyle{cited}%
{\topsep}%
{\topsep}%
{\itshape}%
{}%
{\textcolor{lipicsGray}{$\blacktriangleright$}\nobreakspace\sffamily\bfseries}%
{}%
{.5em}%
{\thmname{#1}\thmnumber{ #2}{ \normalfont\thmnote{#3}}.}%
\theoremstyle{cited}
\newtheorem{citedlemma}[theorem]{Lemma}
\crefname{citedlemma}{Lemma}{Lemmas}
\Crefname{citedlemma}{Lemma}{Lemmas}

\crefname{citedtheorem}{Theorem}{Theorems}
\Crefname{citedtheorem}{Theorem}{Theorems}
\newtheorem{fact}[theorem]{Fact}
\crefname{fact}{Fact}{Facts}
\Crefname{fact}{Fact}{Facts}

\usepackage{xpatch}
\usepackage{apptools}
\usepackage[symbol]{footmisc}

\makeatletter
\xpatchcmd{\thmt@restatable}%
{\csname #2\@xa\endcsname\ifx\@nx#1\@nx\else[{#1}]\fi}%
{\IfAppendix{\csname #2\@xa\endcsname}{\csname #2\@xa\endcsname\ifx\@nx#1\@nx\else[{#1}]\fi}}%
{}{} %
\makeatother

\usepackage[export]{adjustbox}
\usepackage[space]{cite}%

\addto\extrasUSenglish{%
}

\newcommand{\ie}{i.\@e., }
\newcommand{\eg}{e.\@g., }
\newcommand{\Eg}{E.\@g., }

\newcommand{\EMST}[0]{\ensuremath{\mathrm{EMST}}}
\newcommand{\RNG}[0]{\ensuremath{\mathrm{RNG}}}
\newcommand{\kRNG}[1]{\ensuremath{#1\text{-}\mathrm{hRNG}}} %
\DeclareMathOperator{\DT}{DT}
\DeclareMathOperator{\Slab}{Slab}
\DeclareMathOperator{\dist}{dist}
\newcommand{\edge}[2]{\ensuremath{#1#2}} %
\newcommand{\wit}[2]{\ensuremath{#1#2}} %

\usepackage{booktabs} %
\usepackage{xcolor} %

\usepackage[normalem]{ulem}                                               %

\usepackage[leftbars,xcolor]{changebar}
\cbcolor{red!65!black}

\begin{document}

\maketitle
\begin{abstract}
Let $S$ be a set of $n$ points in the plane. The $k$-hop relative neighborhood graph contains an edge~$pq$ if and only if every path in $S$ from $p$ to $q$ with at most $k$ edges has an edge of length at least $d(p,q)$. For $k=2$, this is the classical relative neighborhood graph. If all pairwise distances are distinct, the graphs form a nested family that ends at the minimum spanning tree for $k=n-1$. We give the first subquadratic algorithms for every constant $k \ge 3$. We construct the 3-hop relative neighborhood graph in $O(n \log^3 n)$ time. For an edge $pq$ of the classical relative neighborhood graph, a 3-hop path that excludes $pq$ must have the form $p,a,b, q$. We show that, once $a$ is chosen, the search for $b$ can be restricted to the intersection of two open disks of radius $r=d(p,q)$ whose centers are less than $\sqrt{3}\,r$ apart. After $O(n \log n)$ preprocessing, we can find a point in such an intersection, or report that it is empty, in $O(\log^2 n)$ time.
For general $k\ge 3$, we give a construction in $O(k^2 n \log n \log \Delta)$ time, where $\Delta$ is the ratio of the largest to the smallest interpoint distance. Independently of the spread, we obtain $O(k^2 n^{3/2} \log^{O(1)} n)$ expected time for Euclidean distance and $k \ge 3$. Under $L_\infty$ and $L_1$, we obtain $O(k^2n \log^2 n)$ time for $k \ge 3$. 
\end{abstract}

\section{Introduction}

The \emph{relative neighborhood graph} $\RNG(S)$ of a set $S$ of $n$ points in the plane is a classical and well-studied proximity graph~\cite{T80,JT92}.
It consists of all edges $pq$, with $p,q\in S$, for which there exists no third point $a\in S$ such that both edges of the path $paq$ are strictly shorter than $pq$.
We consider a natural generalization of this graph.

\begin{figure}
    \centering
    \includegraphics*{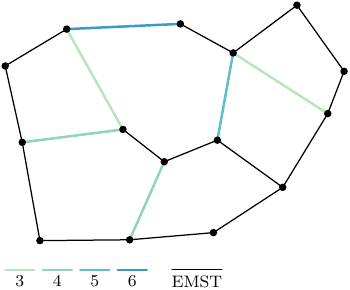}
    \caption{
    The relative neighborhood graph $\kRNG{2}(S)$ of a point set $S$.
    Edges of color $j$ are part of all $\kRNG{k}(S)$ with $k < j$.
    Edges (black) of the $\EMST(S)$ are part of all graphs.
    }
    \label{fig:intro}
\end{figure}

For $k\ge 2$, the \emph{$k$-hop relative neighborhood graph} $\kRNG{k}(S)$ of $S$ consists of all edges $pq$, with $p,q\in S$, for which there is no path from $p$ to $q$ consisting of at most $k$ edges that are all strictly shorter than $pq$.
Hence $\kRNG{2}(S)=\RNG(S)$, and $\kRNG{k}(S)\subseteq\kRNG{(k-1)}(S)$ for every $k\ge 3$.
The graph $\kRNG{(n-1)}(S)$ keeps exactly the edges accepted by Kruskal's algorithm, so it equals $\EMST(S)$ if all pairwise distances are unique.
It is well known that the Delaunay triangulation $\DT(S)$ contains $\RNG(S)$, and thus we have the hierarchy
\[
  \EMST(S)=\kRNG{(n-1)}(S)\subseteq\dots\subseteq\kRNG{3}(S)\subseteq\kRNG{2}(S)\subseteq\DT(S).
\]
\autoref{fig:intro} gives an edge-by-edge view of this hierarchy. Suppose $j$ is the minimum number of hops needed to reach $q$ from $p$ using only edges shorter than $pq$. Then $pq$ survives exactly while $k<j$. If
there is no such path, $pq$ survives for every $k$.

\subparagraph{Motivation.} Our interest in these graphs comes from a classical question in stochastic geometry.
For $n$ points sampled uniformly at random in the unit square, the expected length of the Euclidean minimum spanning tree is asymptotic to $c\sqrt{n}$~\cite{S88}; see also~\cite{BHH59}.
The known bounds are $0.6289\le c\le 0.7072$; the upper bound is due to Gilbert~\cite{G65} and the lower bound is recent~\cite{DERS25}.
Whether an edge belongs to $\EMST(S)$ can depend on points arbitrarily far from it, but whether $pq$ is an edge of $\kRNG{k}(S)$ depends only on the points whose distance to $p$ or to $q$ is at most $k/2$ times the length of $pq$.

For $k\ge 3$, the total length of a $\kRNG{k}(S)$ is at most $(1+2/(\lceil k/2\rceil-1))$ times that of $\EMST(S)$. This follows from the cycle condition by Kanj, Perkovi\'c and Xia~\cite{KPX08}. It has been proposed to use this locality to estimate the upper bound by methods from stochastic geometry~\cite{DEHPRST}. An efficient construction  would allow testing on large samples how quickly the bounds decrease as $k$ grows.

The hop hierarchy also captures information about one-dimensional Vietoris–Rips persistence. When all pairwise distances are distinct, the edges of $\RNG(S)\setminus\EMST(S)$ are exactly the birth edges of the positive-length persistence intervals~\cite[Lemma~5.10]{KMRT}. Higher levels of the hierarchy retain the birth edges of intervals with large death-to-birth ratios. In particular, the Euclidean $3$-hop RNG contains the birth edge of every interval $[b,d)$ with $d/b\ge\sqrt2$, and this threshold is sharp. More generally, for every integer $m\ge 1$, the $(3m-1)$-hop RNG contains the birth edge of every interval with $d/b>m$.

\subparagraph{Related work.}
Both \RNG(S) and \EMST(S) can be computed in $O(n \log n)$ time in the Euclidean plane~\cite{supowitRelativeNeighborhoodGraph1983}. To test whether $pq$ belongs to $\RNG(S)$, it suffices to test its lune for emptiness. The lune consists of all points strictly closer to both endpoints than the endpoints are to each other. An input point in the lune supplies the two hops that exclude $pq$.

For $k\ge 3$, membership is not determined by the emptiness of a fixed region, since a witness path can use up to $k-1$ further points that only jointly bridge the distance from $p$ to $q$. Instead, $pq$ is an edge of $\kRNG{k}(S)$ exactly if $p$ and $q$ are more than $k$ hops apart in the graph that connects all pairs of points at distance less than 
the distance from $p$ to $q$.
For a single pair, this is the decision version of the reverse shortest path problem in unit disk graphs, which has received much attention recently~\cite{WZ23,KKSS23,CH25}, and in the Euclidean case one breadth-first search answers it in $O(n\log n)$ time~\cite{cabelloShortestPathsIntersection2015}.
To construct $\kRNG{k}(S)$, we need this test for all $O(n)$ edges of $\RNG(S)$, each with its own threshold. A separate breadth-first search for each of these edges gives an $O(n^2\log n)$-time algorithm. 
On the other hand, in the algebraic decision tree model~\cite{benorLowerBoundsAlgebraic1983}, we observe that computing $\kRNG{k}(S)$ for any $k \ge 2$ requires $\Omega(n \log n)$ time, since the closest pair of $S$ is an edge of $\EMST(S) \subseteq \kRNG{k}(S)$ and can be found by scanning the $O(n)$ edges of $\kRNG{k}(S)$.

For topology control in wireless networks, Kanj, Perkovi\'c and Xia~\cite{KPX08} considered the relative neighborhood graph of a unit disk graph~$U$.
From this graph they remove every edge $pq$ that is the longest edge of a cycle (in the graph) whose points can all be reached from $p$ (or $q$) by paths of at most $k$ edges of~$U$; see also~\cite{LWS04}.
The resulting graph differs from the ones we study, since hops are counted in the fixed graph $U$ rather than with respect to the length of $pq$.
They gave several properties of this graph and a $k$-local distributed algorithm for computing it.

Finally, a different generalization of the relative neighborhood graph, which allows up to $k-1$ points in the lune, was studied in~\cite{CTL92,SU1991231,AgarwalM92}. 
The algorithm of Su and Chang~\cite{SU1991231} runs in $O(k^2 n \log n + k\, n^{5/3} \log n)$ time.

\subsection{Our Contributions}

Our results are summarized in \autoref{tab:results}.
We give the first algorithms that compute $\kRNG{k}(S)$ in subquadratic time for constant $k \ge 3$, for a set $S$ of $n$ points in the plane. 

All our algorithms start with candidate edges from $\RNG(S)$. A witness walk against a candidate $pq$ is a walk from $p$ to $q$ with at most $k$ hops, each strictly shorter than $pq$. Our task is to identify the candidates that admit such a
walk.

We outline our results in the order in which they appear in the paper, beginning with the candidate-edge reduction common to all our algorithms. 
\subparagraph{A Common First Step: Reducing the candidate set (\autoref{sec:candidates}).}
We group the candidate edges by length and cover the endpoints of the edges of each group by a grid of boxes that are small compared to this length.
Between two boxes, we keep only the shortest candidate edge $pq$ of the group, as the walk $p'pqq'$ excludes any other such edge $p'q'$ for every $k \ge 3$.

\subparagraph{Spread-sensitive construction in $O(k^2 n\log n\log\Delta)$ time (\autoref{sec:spread-sensitive}).} For every remaining candidate edge $pq$, we run $k-1$ rounds of the breadth-first search of Cabello and Jej{\v c}i{\v c}~\cite{cabelloShortestPathsIntersection2015}, restricted to the points near~$p$. Every point takes part in $O(k^2)$ searches per group, and there are $O(\log \Delta)$ groups, where $\Delta$ is the spread of $S$. 
For $n$ points sampled uniformly at random in the unit square, $\Delta$ is polynomial in $n$ with high probability, so the running time becomes $O(k^2 n \log^2 n)$. %

\subparagraph{Euclidean \kRNG{3} in $O(n\log^3 n)$ time (\autoref{sec:3rng}).} For $k = 3$, a witness walk has the form $pabq$, and we search for its middle hop $ab$ directly. If $a$ and $b$ are close, we use a grid and cell neighborhood to find them. Otherwise, we enumerate $O(n \log n)$ candidates for $a$ with a well-separated pair decomposition and search for $b$ in the \emph{lens} of the disks of radius $d(p,q)$ around $a$ and $q$. As the lune of $pq$ is empty, this lens is never too thin, and we answer such lens queries in $O(\log^2 n)$ time, which may be of independent interest.

\subparagraph{$L_\infty$, $L_1$ and Euclidean \kRNG{k} with $k \ge 3$ (\Cref{sec:frontier,sec:linf,sec:krng}).} Under $L_\infty$ and $L_1$, we obtain an $O(k^2 n\log^2 n)$-time construction for $k\ge 3$. Under Euclidean distance, we obtain an $O(k^2 n^{3/2}\log^{O(1)} n)$ expected-time construction for $k\ge 3$. For each candidate edge $pq$, the framework searches from $p$ one hop at a time. At each level, it retains a frontier set sufficient to reach the next level. These sets have total size
$O(k^2 n\log n)$ over all candidates and levels. \Cref{sec:linf,sec:krng} give the hop oracles used to search from these sets, which may be of independent interest.

\begin{table}[h]
    \centering
    \begin{tabular}{lllll}
        \toprule
        Distance & $k$ & Construction time & &\\
        \midrule
        Euclidean & $3$ & $O(n \log^3 n)$ & \autoref{thm:3rng} &(\autoref{sec:3rng})\\
        Euclidean & $\ge 3$ & $O(k^2 n \log n \log \Delta)$ & \autoref{thm:spread} & (\autoref{sec:spread-sensitive})\\
        Euclidean & $\ge 3$ & $O(k^2 n^{3/2} \log^{O(1)} n)$ expected & \autoref{thm:krng} &(\autoref{sec:krng})\\
        $L_\infty$ and $L_1$ & $\ge 3$ & $O(k^2 n \log^2 n)$ & \autoref{theorem:linf} &(\autoref{sec:linf})\\
        \bottomrule
    \end{tabular}
    \caption{Construction time for $\kRNG{k}(S)$ of $n$ points in $\mathbb R^2$ for spread~$\Delta$.}
    \label{tab:results}
\end{table}

\subsection{Definitions and Notation}
Let $S\subseteq \mathbb R^2$ be a set of $n$ points with pairwise unique distances.
We primarily study $\kRNG{k}(S)$ for $k \ge 3$ under the Euclidean and the $L_\infty$ distance. However, some results also hold for every $L_\rho$ distance $d_\rho$ with $\rho \in [1, \infty]$. 
For points $a, b \in \mathbb R^2$ with coordinates $a_x, a_y$ and $b_x, b_y$, we have $d_\rho(a,b) = (|a_x - b_x|^\rho + |a_y - b_y|^\rho)^{1/\rho}$ for $\rho < \infty$ and $d_\infty(a,b) = \max(|a_x - b_x|, |a_y - b_y|)$.
Let $D_\rho(p, r) = \{x \in \mathbb R^2 \mid d_\rho(p, x) < r\}$ be the open $L_\rho$ ball of radius $r$ around $p$, \ie an open disk for $\rho = 2$ and an open axis-parallel square for $\rho = \infty$.
For a point set $A$, let $D_2(A)$ be the closed smallest enclosing disk of its bounding box and $\dist(A,B)$ denote the minimum Euclidean distance between $D_2(A)$ and $D_2(B)$.
The \emph{spread} of $S$ is $\Delta = \frac{\max_{p,q \in S} d_2(p,q)}{\min_{p,q \in S} d_2(p,q)}$.

\begin{fact}\label{fact:lp-vs-l2}
    Every $d_\rho$ is within a factor $\sqrt 2$ of the Euclidean distance, \ie for all $u, v \in \mathbb R^2$ and $\rho \in [1, \infty]$ we have $\tfrac{1}{\sqrt 2}\, d_2(u,v) \le d_\infty(u,v) \le d_\rho(u,v) \le d_1(u,v) \le \sqrt 2\, d_2(u,v)$.
\end{fact}

For a radius $r > 0$, let $G_r(S)$ be the undirected graph on $S$ in which two distinct points $a, b$ are adjacent if $d_\rho(a,b) < r$. 
For $\rho = 2$, this is a unit disk graph up to scaling~\cite{cabelloShortestPathsIntersection2015}.
We call its edges \emph{hops}. %
If $G_r(S)$ with $r = d_\rho(p,q)$ contains a walk between $p$ and $q$ with at most $k$ hops, and only then, we have $\edge{p}{q} \notin \kRNG{k}(S)$.
Such a walk is a \emph{witness walk} against~$\edge{p}{q}$.
The \emph{lune} of $\edge{p}{q}$ is $D_\rho(p, r) \cap D_\rho(q, r)$; it contains no point of $S$ exactly if $\edge{p}{q} \in \RNG(S)$.

\newcommand{\secCandidates}{Reducing the Candidate Edges}
\section{\secCandidates}\label{sec:candidates}

\begin{figure}[h]
    \centering
    \includegraphics{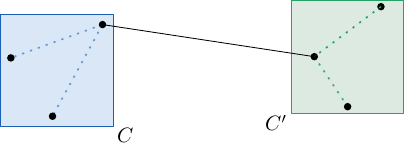}
    \caption{Only the shortest edge between two regions $C, C'$ of small diameter can be an edge of $\kRNG{k}(S)$ for $k \ge 3$.}
    \label{fig:edge-dominance}
\end{figure}

    Since  $\kRNG{k}(S) \subseteq \RNG(S)$, we call the edges $E$ of $\RNG(S)$ the \emph{candidate edges}. 
    This set has size~$O(n)$ and can be computed in $O(n \log n)$ time (for the Euclidean distance see Supowit~\cite{supowitRelativeNeighborhoodGraph1983} and for $L_\infty$ in general position see \autoref{sec:linf}).
	To compute $\kRNG{k}(S)$ with $k \ge 3$, we identify the candidate edges that have a witness walk with at most $k$ hops.
	In this section, we show a preprocessing technique that reduces $E$ to a set $\bar E \subseteq E$ that still contains every edge of $\kRNG{k}(S)$.
The following lemma lets us discard all but the shortest candidate edge between two small regions, since the shortest edge is the middle hop of a witness walk against every other edge between them, see \autoref{fig:edge-dominance}.

\renewcommand*\thefootnote{\fnsymbol{footnote}}%
\begin{restatable}[\protect\footnote{Due to space restrictions, proofs of results marked by $\ast$ are moved to the appendix.}]
{lemmastar}{lemmaOneCandidatePerGroup}\label{lemma:one-candidate-per-group}
    For any $d_\rho$ and $r > 0$, let $C, C' \subseteq \mathbb R^2$ be regions of diameter less than $r$ and $E \subseteq (S \cap C) \times (S \cap C')$ be a set of edges with length at least $r$.
    Then no edge of $E$ other than its shortest edge is an edge of $\kRNG{k}(S)$ for any $k \ge 3$.
\end{restatable}
\renewcommand*\thefootnote{\arabic{footnote}}%
\begin{proof}
    Let $\edge{p_i}{q_i}$ be the shortest edge of $E$ and consider any other edge $\edge{p_j}{q_j}$ of $E$ with $p_i, p_j \in C$ and $q_i, q_j \in C'$.
    We show that $p_jp_iq_iq_j$ is a witness walk against $\edge{p_j}{q_j}$.
    If $p_j = p_i$ or $q_j = q_i$, we omit the repeated point, so the walk has at most three hops.

    It remains to show that every hop of the walk is shorter than $d_\rho(p_j, q_j)$.
    Since every edge of $E$ has length at least $r$ and $\edge{p_i}{q_i}$ is the shortest edge, we have $r \le d_\rho(p_i, q_i) < d_\rho(p_j, q_j)$.
    The points $p_j$ and $p_i$ both lie in $C$, which has diameter less than $r$, so $d_\rho(p_j, p_i) < r < d_\rho(p_j, q_j)$.
    Analogously, $q_i$ and $q_j$ both lie in $C'$, so $d_\rho(q_i, q_j) < r < d_\rho(p_j, q_j)$.
    Hence, $p_jp_iq_iq_j$ is a witness walk against $\edge{p_j}{q_j}$ and we have $\edge{p_j}{q_j} \notin \kRNG{k}(S)$ for every $k \ge 3$.
\end{proof}

\subsection{Box-Coverings}\label{subsec:box-coverings}
\begin{figure}[h]
    \centering
    \includegraphics{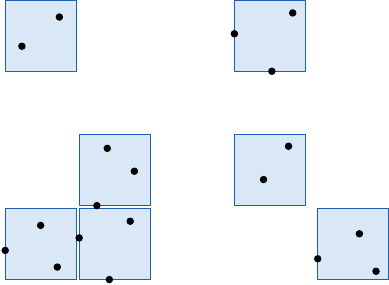}
    \caption{A box-covering of a point set.}
    \label{fig:box-covering}
\end{figure}

A \emph{box-covering} of a point set $S' \subseteq S$ with box size $h > 0$ is a partition of $S'$ into square cells $C_1, \dots, C_m \subset \mathbb R^2$, called \emph{boxes} of side length $h$, see \autoref{fig:box-covering}.

\begin{restatable}[$^\ast$]{lemmastar}{lemmaBoxCovering}\label{lemma:box-covering}
    We can build a box-covering of $S' \subseteq S$ with box size $h$ and at most $|S'|$ boxes in time $O(|S'| \log n)$, and find the box containing a point in time $O(\log n)$.
\end{restatable}
\begin{proof}
    To compute a box-covering we first consider the points sorted along their $x$-coordinates.
    Greedily cover the points by intervals of length $h$, by repeatedly starting a new interval at the next point not yet covered.
    Repeat this process for the points sorted along their $y$-coordinates.
    A point $p \in S'$ lies in the box $C_i$, that is induced by the two intervals it was covered with.
    In particular, if we have $p_x \in [x_j, x_j'] \subset \mathbb R$ and $p_y \in [y_\ell, y_\ell'] \subset \mathbb R$ we have $C_i = [x_j, x_j'] \times [y_\ell, y_\ell']$.
    Observe that we have at most $|S'|$ boxes.
    To look up a box efficiently, we build a balanced binary tree on the occupied $x$-intervals and secondary trees on the occupied $y$-intervals allowing lookup of a box in time $O(\log n)$.
    All steps take time $O(|S'| \log n)$.%
\end{proof}%
Let $E \subseteq S^2$ be a set of $O(n)$ edges and consider any $d_\rho$.
We build a \emph{family of box-coverings} on the edges $E$.
To this end we partition $E$ into \emph{length classes} $E_1, \dots, E_t$ as follows.
Let $r_1$ be the length of the shortest edge in $E$ and let $E_1$ contain the edges of $E$ with length in $[r_1, 2r_1)$.
For $j > 1$, let $r_j$ be the length of the shortest edge in $E \setminus (E_1 \cup \dots \cup E_{j-1})$ and let $E_j$ contain the remaining edges with length in $[r_j, 2r_j)$.
Observe that $r_{j+1} \ge 2 r_j$.
For every class $E_j$ we build a box-covering $\mathcal C_j$ with side length $\frac{r_j}{4}$ on the endpoints of the edges of $E_j$.

Boxes of side length $\frac{r_j}{4}$ have diameter less than $r_j$ under $d_\rho$.
Hence, by \autoref{lemma:one-candidate-per-group}, for every pair of boxes in every class, we only need to keep the shortest edge between them when computing $\kRNG{k}(S)$ for $k \ge 3$.
Let $\bar E \subseteq E$ be the set of edges that are the shortest between their boxes in the family of box-coverings.

\begin{restatable}[$^\ast$]{lemmastar}{lemmaBoxCoveringFamily}\label{lemma:box-covering-family}
    We can compute the family of box-coverings on $E$ in time $O(n \log n)$, together with the set $\bar E$ of shortest edges between pairs of boxes. Afterward, we can find the shortest edge between two boxes in time $O(\log n)$.
\end{restatable}
\begin{proof}
    To compute the length classes we sort $E$ by length in time $O(n \log n)$.
    By \autoref{lemma:box-covering}, we build $\mathcal C_j$ on the at most $2|E_j|$ endpoints of the edges of $E_j$ in time $O(|E_j| \log n)$.
    Since $|E| = O(n)$, building the whole family takes time $O(n \log n)$.

    We can compute $\bar E$ in time $O(n \log n)$, for example by inserting the edges into a tree with their class and box-pair as their keys with lexicographic ordering and only keeping the shortest edge for every key.
    This also allows us to look up the shortest edge of a pair of boxes in time $O(\log n)$.
\end{proof}

\newcommand{\secSpread}{A Simple Spread-Sensitive Algorithm}
\section{\secSpread}\label{sec:spread-sensitive}

Let $\Delta$ be the spread of $S$.
In this section we give a simple algorithm to compute $\kRNG{k}(S)$ for any $k \ge 3$ in time $O(k^2 n \log n \log \Delta)$.

We compute the candidate edges $E$ in time $O(n \log n)$~\cite{supowitRelativeNeighborhoodGraph1983}.
We build the family of box-coverings on $E$, \ie a box-covering $\mathcal C_j$ of the endpoints of $E_j$ for every length class $E_j$ of edges with length in $[r_j, 2r_j)$, and compute the set $\bar E \subseteq E$ of edges that are the shortest between their boxes in time $O(n \log n)$ by \autoref{lemma:box-covering-family}.
We also build a 2d range tree on $S$ with fractional cascading in time $O(n \log n)$, which reports the $m$ points of $S$ in an axis-parallel rectangle in time $O(\log n + m)$~\cite{debergComputationalGeometryAlgorithms2008}.

To check if an edge $pq \in \bar E$ is in $\kRNG{k}(S)$ we check if a witness walk against it with at most $k$ hops exists.
Every point of such a walk other than $q$ is reached from $p$ with fewer than $k$ hops, hence it has distance less than $k \cdot d_2(p,q)$ to $p$.
With $r = d_2(p,q)$, these points lie in the square $D_\infty(p, kr) \supseteq D_2(p, kr)$.

Let $S_{pq} = D_\infty(p, kr) \cap (S \setminus \{q\})$, which we report with the range tree.
We run the breadth-first search of \cite{cabelloShortestPathsIntersection2015} from $p$ in the subgraph of $G_r(S)$ induced by $S_{pq}$.
Their algorithm assumes closed disks.
Since pairwise distances are unique and we have $q \notin S_{pq}$, no pair of points in $S_{pq}$ has exact distance $r$, hence the algorithm is applicable.
Round $i$ of this search algorithm finds all points that are reached from $p$ with $i$ hops but not with fewer by~\cite[Lemma~2]{cabelloShortestPathsIntersection2015}.
We stop the search after $k-1$ rounds and check if any point that we reached is adjacent to $q$ in $G_r(S)$.
Such a point exists exactly if there is a witness walk against $\edge{p}{q}$ with at most $k$ hops, in which case we exclude $\edge{p}{q}$ from $\kRNG{k}(S)$.

To analyze the runtime of our algorithm we first show that a point $s \in S$ is contained in $S_{pq}$ for only $O(k^2)$ edges $\edge{p}{q}$ of a length class.
Let $E_j$ be a length class corresponding to interval $[r_j, 2r_j)$.
If $s \in S_{pq}$ for an edge $\edge{p}{q} \in \bar E \cap E_j$, then $d_2(p, s) \le \sqrt 2\, k\, d_2(p,q) < 2\sqrt 2\, k r_j$, \ie the endpoint $p$ lies in a box of $\mathcal C_j$ within distance $2\sqrt 2\, k r_j$ of $s$.
Since the boxes of $\mathcal C_j$ are disjoint and have side length $\frac{r_j}{4}$, only $O(k^2)$ boxes of $\mathcal C_j$ are within distance $2\sqrt 2\, k r_j$ of $s$.
Each of these $O(k^2)$ boxes contains only $O(1)$ endpoints of the edges of $\bar E \cap E_j$, since the other endpoint of such an edge lies in one of the $O(1)$ boxes within distance $2r_j$, and $\bar E$ contains at most one edge between two boxes.
Hence, we have $\sum_{\edge{p}{q} \in \bar E \cap E_j} |S_{pq}| = O(k^2 n)$.

For an edge $\edge{p}{q}$, the range query reports $S_{pq}$ in time $O(\log n + |S_{pq}|)$, which sums up to $O(n \log n)$ plus the total size of the sets $S_{pq}$ over the $O(n)$ edges of $\bar E$.
The algorithm of \cite{cabelloShortestPathsIntersection2015} takes time $O(|S_{pq}| \log n)$.
Therefore, we require time $O(k^2 n \log n)$ for one class.
Since $r_{j+1} \ge 2r_j$, there are $O(\log \Delta)$ classes, which gives $O(k^2 n \log n \log \Delta)$ time in total.
\begin{restatable}[$^\ast$]{theoremstar}{theoremSpread}\label{thm:spread}
    For any $k \ge 3$, in time $O(k^2 n \log n \log \Delta)$ we can compute $\kRNG{k}(S)$ for a set of $n$ points $S \subseteq \mathbb R^2$ with spread $\Delta$.
\end{restatable}

\newcommand{\secThreeRng}{Euclidean \kRNG{3} in $O(n \log^3 n)$ Time}
\section{\secThreeRng}\label{sec:3rng}

For $k=3$, the geometry of witness walks yields a near-optimal construction time.

Throughout this section, let $\bar E \subseteq E$ be the reduced set of candidate edges of \autoref{lemma:box-covering-family} for the family of box-coverings and let $\edge{p}{q} \in \bar E$ be a candidate edge and $r = d_2(p,q)$.
    Since its lune is empty, a witness walk against $\edge{p}{q}$ with at most three hops has the form $pabq$, and we call its middle hop $\wit{a}{b}$ a \emph{witness} against $\edge{p}{q}$.
    For any $d_\rho$ and $r > 0$, a hop $\wit{x}{y}$ of $G_r(S)$ is \emph{short} if $d_\rho(x,y) \le \frac{1}{4}r$ and \emph{long} otherwise.
    We call a witness $\wit{a}{b}$ \emph{short} or \emph{long} if it is a short or long hop, respectively. We handle both types separately.
    For $a \in D_2(p,r)$, a suitable $b$ is a point of $S$ in the \emph{lens} $D_2(a,r) \cap D_2(q,r)$.
    
Without further structure, such a lens can be arbitrarily thin, 
and searching it is expensive. 
For $k = 3$, however, the walk $pabq$ is constrained from both ends:
$a$ is close to $p$, $b$ is close to $q$, and the lune of $\edge{p}{q}$ is empty.
We show that this keeps $a$ within distance $\sqrt 3\, r$ of $q$, so the lenses we have to search are never too thin.
This is what distinguishes $k = 3$ from $k \ge 4$, where the inner points of a witness walk are not tied to both endpoints.

\subsection{Geometry of Witnesses}\label{subsec:witness-geometry}
\begin{figure}[h]
    \centering
    \includegraphics{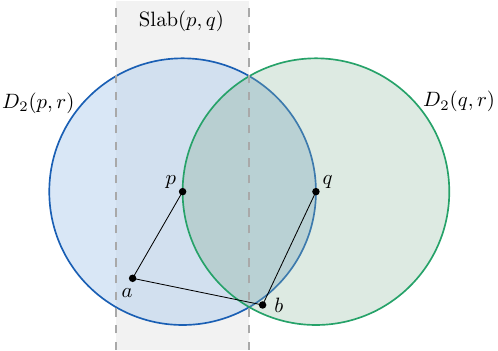}
    \caption{Since $d_2(a,b) < r$ and $b$ lies to the right of the bisector of $p$ and $q$, the point $a$ lies within distance $r$ of the bisector, \ie in $\Slab(p,q)$.}
    \label{fig:witness-slab}
\end{figure}

For two points $p,q \in \mathbb R^2$ let $\Slab(p, q) \subset \mathbb R^2$ denote the open region bounded by the bisector of $p$ and $q$ and the parallel line at distance $d_2(p,q)$ such that $p \in \Slab(p, q)$, see \autoref{fig:witness-slab}.

\begin{restatable}[$^\ast$]{lemmastar}{lemmaWitnessSlab}\label{lemma:witness-slab}
    Let $\edge{p}{q} \in \RNG(S)$ and $\wit{a}{b}$ be a witness against $\edge{p}{q}$ with $a \in D_2(p, d_2(p,q))$. Then we have $a \in \Slab(p, q)$ and $b \in \Slab(q, p)$.
\end{restatable}
\begin{proof}
    We show that $a$ cannot lie outside or on the bounding lines of $\Slab(p, q)$, thus $a \in \Slab(p,q)$. By symmetry $b \in \Slab(q,p)$ will follow.

    W.l.o.g\@. we assume that $p$ and $q$ share their $y$-coordinate and $p$ lies to the left of $q$ (see \autoref{fig:witness-slab}).
    Let $r = d_2(p,q)$ and $H_p, H_q \subset \mathbb R^2$ be the closed halfplanes induced by the bisector of $p$ and $q$, such that $p \in H_p$ and $q \in H_q$.
    Since $pabq$ is a walk in $G_r(S)$, we have $a \in D_2(p, r)$ and $b \in D_2(q, r)$ in addition to $d_2(a,b) < r$.

    Observe that $H_q \cap D_2(p, r) \subset D_2(p, r) \cap D_2(q, r)$, \ie points within proximity of $p$ that lie on the other side of the bisector, lie in the lune.
    Since $\edge{p}{q}\in \RNG(S)$, the lune is empty, \ie we have $a \notin D_2(p, r) \cap D_2(q, r)$ and $a \notin H_q$ follows.
    By symmetry, we also have $b \notin H_p$, \ie $a$ and $b$ lie on different sides of the bisector.

    We have $d_2(a,b) < r$, thus $a$ must be within distance $r$ of the bisector of $p, q$.
    Therefore, $a \in \Slab(p, q)$ follows.
\end{proof}

\begin{restatable}[$^\ast$]{corollarystar}{corollaryWitnessDistance}\label{corollary:witness-distance}
    Let $\edge{p}{q} \in \RNG(S)$, $r = d_2(p,q)$ and $\wit{a}{b}$ be a witness against $\edge{p}{q}$ with $a \in D_2(p, r)$ and $b \in D_2(q, r)$.
    Then we have $d_2(a,q) < r\sqrt{3}$ and $d_2(b,p) < r\sqrt{3}$.
\end{restatable}
\begin{proof}
    By \autoref{lemma:witness-slab}, $a$ lies in $D_2(p,r) \cap \Slab(p,q)$.
    Within this region, the distance to $q$ is maximized at the points $u, u'$ where $\partial D_2(p,r)$ meets the far boundary line of the slab.
    In the isosceles triangle $\triangle upq$ the angle at $p$ is $120^\circ$, so the side $uq$ has length $r\sqrt{3}$.
    The bound for $b$ follows by symmetry.
\end{proof}

\subsection{Disk and Lens Queries}\label{subsec:queries}
In this subsection we give data structures for range queries on $S$ whose ranges are bounded by circular arcs  and line segments.
We use them in \Cref{subsec:short-witnesses,subsec:long-witnesses}, but they might be of interest in their own right.

\subparagraph*{Range Disk Queries.}
Given a point $p \in \mathbb R^2$, a radius $r$ and an axis-parallel rectangle $R \subset \mathbb R^2$, 
a \emph{range disk query} asks for any point $q \in S$ in $D_2(p, r) \cap R$. 
Equivalently, whether the nearest neighbor of $p$ in $S \cap R$ has distance less than $r$. 
Such range-restricted nearest-neighbor queries are a standard application of multi-level data structures~\cite{bentleyDecomposableSearchingProblems1979}: a $2d$ range tree on $S$ whose canonical subsets store their Voronoi diagrams, which we compute by merging bottom up~\cite{aurenhammerVoronoiDiagramsDelaunay2013}.

\begin{lemma}\label{lemma:range-disk-query}
    We can answer a range disk query in time $O(\log^3 n)$ with $O(n \log^2 n)$ preprocessing time and space.
\end{lemma}

\begin{figure}
    \centering
    \includegraphics{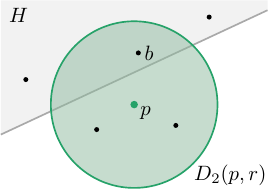}
    \caption{A cap query asks for a point of $S$ in $D_2(p,r) \cap H$, such as $b$.}
    \label{fig:cap-query}
\end{figure}

\subparagraph*{Cap Queries.}
Given a point $p \in \mathbb R^2$, a radius $r \in \mathbb R_{>0}$ and a closed halfplane $H \subset \mathbb R^2$ whose bounding line has a fixed orientation $\gamma$, 
a \emph{cap query} asks for any point $b \in S$ contained in $D_2(p, r) \cap H$ (see \autoref{fig:cap-query}). 
Cap queries for halfplanes of arbitrary orientation can be answered in time $O(n^\varepsilon)$ for any $\varepsilon > 0$~\cite{sharirSemialgebraicRangeReporting2011}. %
We only need a constant number of fixed orientations, and for each of them a single range restriction suffices: a 1d range tree on $S$, ordered perpendicular to the bounding lines of the halfplanes, whose canonical subsets store their Voronoi diagrams~\cite{bentleyDecomposableSearchingProblems1979, aurenhammerVoronoiDiagramsDelaunay2013}.%
\begin{lemma}\label{corr:cap-query}
    With $O(n \log n)$ preprocessing we can answer a cap query for a fixed orientation in time $O(\log^2 n)$.
\end{lemma}

\subparagraph*{Parallelogram Queries.}
Given a parallelogram $A \subset \mathbb R^2$ whose sides have two fixed orientations $\gamma_1, \gamma_2$, a \emph{parallelogram query} asks for any point $b \in S$ in $A$. 
We can efficiently query for a point of $S$ in $A$ by building a range tree upfront.
For the pair $\gamma_1, \gamma_2$ we transform $S$ such that a parallelogram bounded by line segments with orientations $\gamma_1, \gamma_2$ becomes a rectangle.
On the transformed set, we build a 2d range tree in time $O(n \log n)$ with fractional cascading \cite{debergComputationalGeometryAlgorithms2008}.
Thus, we can find a point of $S \cap A$, if one exists, in time $O(\log n)$.
\begin{lemma}\label{corr:parallelogram-query}
	With $O(n \log n)$ preprocessing we can answer a parallelogram query for a fixed pair of orientations in time $O(\log n)$.
\end{lemma}

\subparagraph*{Lens Queries.}
Given two points $a,q \in \mathbb R^2$  and a radius $r$,
a \emph{lens query} asks for any point $b \in S$ in the lens $D_2(a, r) \cap D_2(q, r)$.
For arbitrary lenses, finding a point requires semialgebraic range searching~\cite{agarwalRangeSearchingSemialgebraic1994, matousekMultilevelPolynomialPartitions2015}, see also \autoref{sec:krng}.
Here it suffices to consider lenses that cannot be arbitrarily thin, in particular we assume an upper bound $\alpha \in (0,1)$ on the distance of $a$ and $q$ relative to $2r$, \ie we have $d_2(a,q) < \alpha 2r$.

A natural idea is to split the lens into two caps along the bisector of $a$ and $q$.
However, the segment $aq$, and thus the bisector, may have arbitrary orientation, while cap and parallelogram queries require a fixed orientation. 
We now show that for $d_2(a,q) < \alpha 2r$ we can decompose our lens into one parallelogram and four caps, while ensuring that all bounding lines come from a set of orientations of constant size.\medskip

\begin{figure}[h]
    \centering
	\includegraphics[page=5]{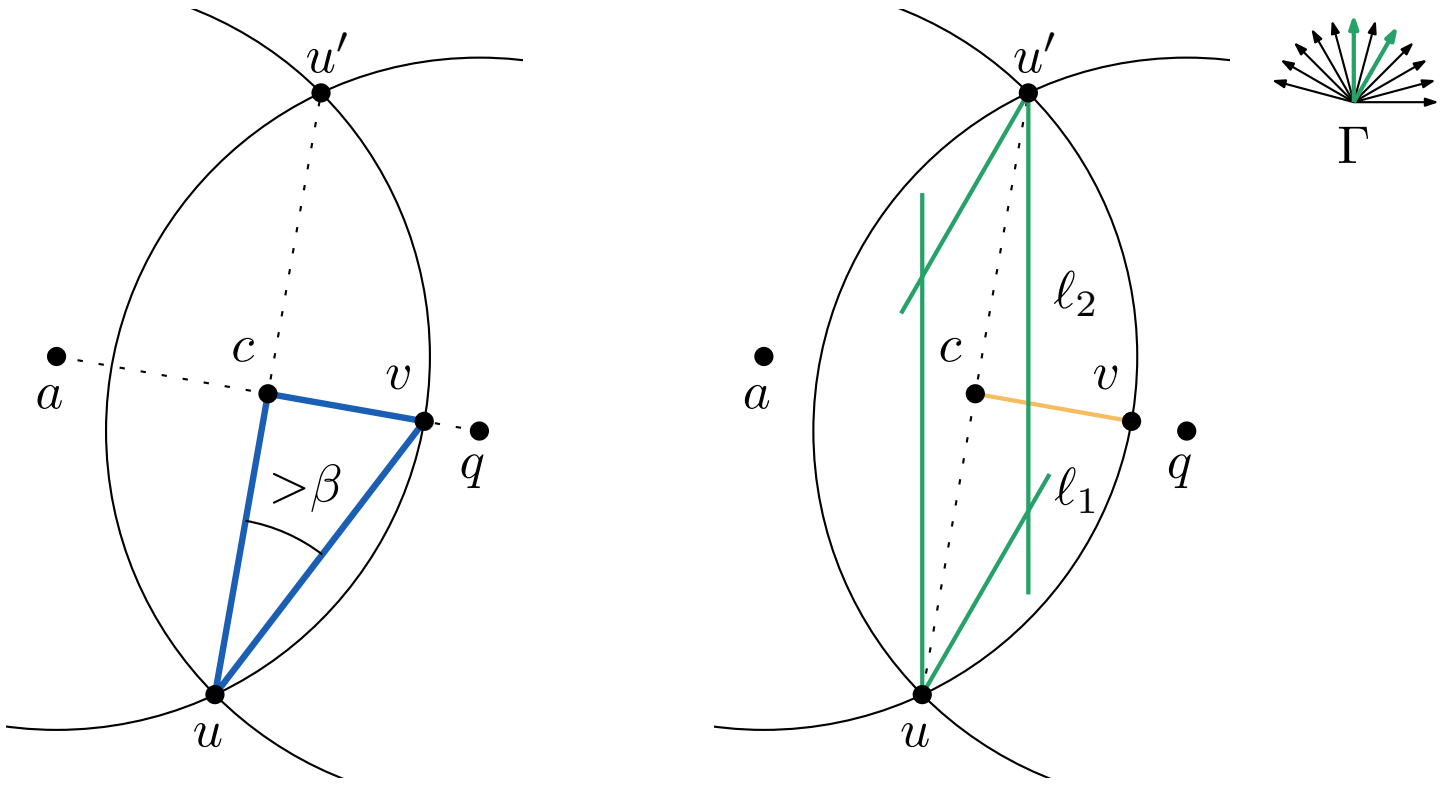}
	\caption{Left: A lens $D_2(a, r) \cap D_2(q, r)$ with $d_2(a, q) < \alpha 2r$ has a triangle $\triangle uvc$ with a minimum angle $\beta$ at $u$ depending on~$\alpha$.
		Right: Lines $\ell_1, \ell_2$ with orientations from $\Gamma$ bound a triangle inside the lens. Together with its rotated copy it forms a parallelogram $A$.}
	\label{fig:lens-triangle-paralellogram}
\end{figure}

Consider \autoref{fig:lens-triangle-paralellogram}. Let $u,u' \in \partial D_2(a, r) \cap \partial D_2(q, r)$ be the two intersection points of the disks.
Let $v = aq \cap \partial D_2(a, r) \cap D_2(q, r)$ be the point where the line containing $aq$ meets the lens boundary on the side of $q$, \ie the one lying on $\partial D_2(a,r)$.
Let $c$ be the midpoint of $a$ and $q$, \ie the intersection point of $aq$ and $uu'$. 
The triangle $\triangle uvc$ has a right angle at~$c$.
The angle of $\triangle uvc$ at $u$ is $\frac{1}{2}\arccos(\frac{d_2(a,q)}{2r})$ and hence converging to $0$ as $d_2(a,q)$ approaches $2r$.
However, since $d_2(a,q) < \alpha 2r$, the angle is always larger than $\beta := \frac{1}{2}\arccos(\alpha)$.
We now consider a finite set of orientations with at most angle $\beta$ between them.
Let $\beta' \le \beta$ be the largest angle such that $m := \frac{180^\circ}{\beta'}$ is an even integer, and let $\Gamma$ be the set of $m$ orientations $i \cdot \beta'$ with $i = 0, \dots, m - 1$.
For example, the bound of \autoref{corollary:witness-distance} gives $d_2(a,q) < r\sqrt{3}$ and implies $\beta = 15^\circ = \beta'$, requiring $|\Gamma| = 12$.

Since the angle at $u$ is larger than $\beta$ we can find two lines $\ell_1, \ell_2$ with orientation $\gamma_1, \gamma_2 \in \Gamma$ respectively such that $\ell_1$ passes through $u$ and $\ell_2$ passes through $u'$ and both intersect the open segment $cv$.
Together with $uu'$ they form a triangle lying in the lens and touching its boundary only at $u$ and $u'$ as shown in \autoref{fig:lens-triangle-paralellogram}.
Together with its copy rotated by $180^\circ$ about $c$, this triangle forms an open parallelogram $A \subset D_2(a, r ) \cap D_2(q,r)$.

Observe that the area of the lens $D_2(a,r) \cap D_2(q, r)$ not covered by the parallelogram $A$ consists of two disjoint regions $R_1, R_2$.
Let $R_1$ be the region closer to $a$.
We can decompose $R_1$ into two partially overlapping caps respectively, \ie $R_1 = D_2(q, r) \cap H_1 \bigcup D_2(q, r) \cap H_2$ where $H_1, H_2$ are closed halfplanes bounded by lines implied by the sides of $A$.
Symmetrically we have $R_2 = D_2(a, r) \cap H_3 \bigcup D_2(a,r) \cap H_4$ for corresponding closed halfplanes $H_3,H_4$.
To summarize, we can decompose $D_2(a,r) \cap D_2(q,r)$ into one parallelogram and four caps as shown in \autoref{fig:lens-decomposition}.
In particular, we have 
\[D_2(a,r) \cap D_2(q,r) = A \bigcup D_2(q, r) \cap H_1 \bigcup D_2(q, r) \cap H_2 \bigcup D_2(a, r) \cap H_3 \bigcup D_2(a,r) \cap H_4.\]
Every straight line bounding any of the above regions has an orientation of the set $\Gamma$ of constant size. 
Thus, a lens query is a combination of cap queries (\autoref{corr:cap-query}) and a parallelogram query (\autoref{corr:parallelogram-query}).    
We have shown the following Lemma.

\begin{restatable}[$^\ast$]{lemmastar}{lemmaLensQuery}\label{lemma:lens-query}
    For any constant $\alpha \in (0,1)$, we can answer a lens query with $d_2(a,q) < \alpha 2r$ in time $O(\log^2 n)$ with $O(n \log n)$ preprocessing time and space.
\end{restatable}

\begin{remark*}
	This allows an alternative algorithm for computing $\RNG(S)$, by testing if the lune induced by every edge $pq$ of $\DT(S)$ is empty in time $O(n \log^2 n)$ total.
\end{remark*}
\newcommand{\lensdecompositionfigurebody}{%
	\centering
	\includegraphics[page=3]{figures/lens-decomposition.pdf}%
}
\begin{figure}[h]
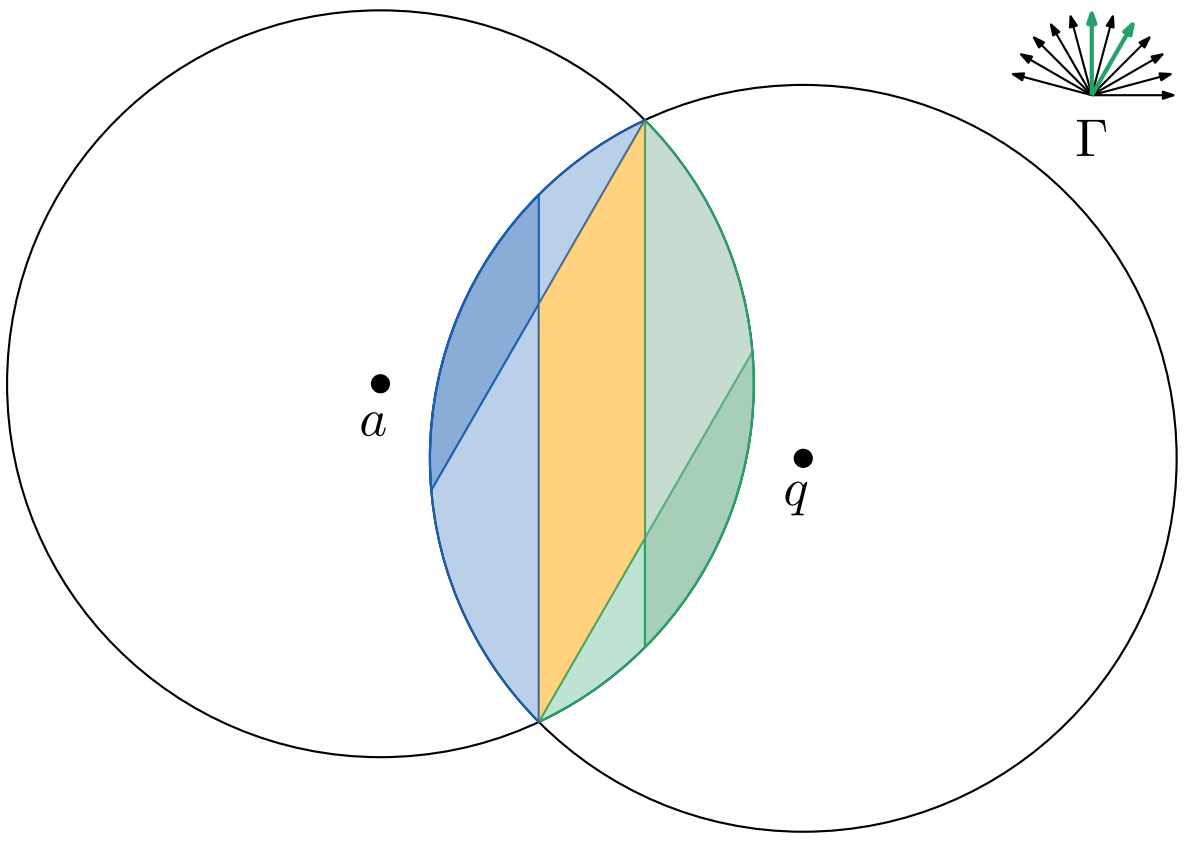

	\lensdecompositionfigurebody
    \caption{Decomposing a lens into a parallelogram and four caps with orientations from~$\Gamma$.}	
    \label{fig:lens-decomposition}
\end{figure}

\subsection{Finding Short Witnesses}\label{subsec:short-witnesses}

In this section we show how to test if an edge $\edge{p}{q} \in \bar E$ with  $r = d_2(p,q)$ has a short witness~$\wit{a}{b}$.%
\smallskip

We consider an implicit uniform grid with side length $\frac{r}{4}$.
Since $d_2(a,b) \le \frac{r}{4}$,  the points $a$ and $b$ lie in the same cell or in neighboring cells. %
Let $\mathcal C_p$ and $\mathcal C_q$ be the sets of cells within distance $r$ of $p$ and $q$, respectively, and let $\mathcal C_p' \subseteq \mathcal C_p$ and $\mathcal C_q' \subseteq \mathcal C_q$ be the cells that contain a point within distance $r$ of $p$ and $q$, respectively.

We can extract  $\mathcal C_p'$ from $\mathcal C_p$ by checking for each cell $C \in \mathcal C_p$  if there is a point in $C$ that is within distance $r$ of $p$. 
Each such check is solved by one range disk query with the disk $D_2(p,r)$ and the cell $C$ as rectangle. 
Since $\mathcal C_p$ and $\mathcal C_q$ have $O(1)$ cells, computing $\mathcal C_p'$ and $\mathcal C_q'$ takes time $O(\log^3 n)$ by \autoref{lemma:range-disk-query}, after $O(n \log^2 n)$ preprocessing time and space.

\begin{figure}
    \centering
    \includegraphics{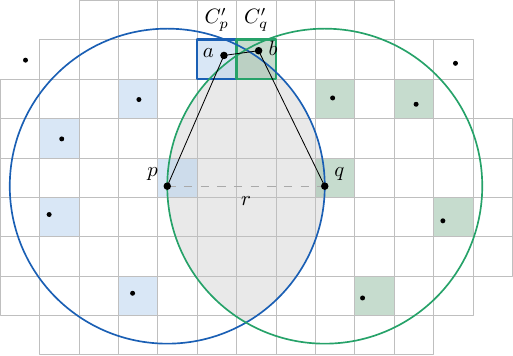}
    \caption{
        The neighboring cells $C_p' \in \mathcal C_p'$ and $C_q' \in \mathcal C_q'$ (bold) contain the short witness $\wit{a}{b}$.}
    \label{fig:short-witness}
\end{figure}

Finally, for each of the $O(1)$ pairs of cells $(C_p', C_q') \in \mathcal C_p'\times \mathcal C_q'$, we check if $C_p' = C_q'$ or if $C_p'$ and $C_q'$ are neighbors, see \autoref{fig:short-witness}.
If such a pair exists, then there are points $a \in C_p' \cap S$ and $b \in C_q' \cap S$ with $d_2(p,a) < r$, $d_2(b,q) < r$ and $d_2(a,b) \le \frac{2 \sqrt{2}}{4}r < r$, \ie $\wit{a}{b}$ is a witness against $\edge{p}{q}$ and thus $\edge{p}{q} \notin \kRNG{3}(S)$.
Note $d_2(a,b)=\frac{2\sqrt{2}}{4}r > \frac{r}{4}$ is possible, so this step may also exclude edges that have a long witness.

Hence, testing a candidate edge $\edge{p}{q} \in \bar E$ takes time $O(\log^3 n)$ after $O(n \log^2 n)$ preprocessing, and testing all $O(n)$ candidate edges takes time $O(n \log^3 n)$.

\begin{lemma}\label{lemma:find-short-witness}
    We can identify the edges of $\bar E$ that have a short witness in time $O(n \log^3 n)$.
\end{lemma}

\subsection{Finding Long Witnesses}\label{subsec:long-witnesses}
In this section we show how to identify all candidate edges with a long witness. 
At a high level our algorithm works as follows.
First, we build a well-separated pair decomposition of~$S$.
By combining properties of well-separated pairs and box-coverings, we will only have to consider a constant number of candidate edges for a well-separated pair.
Finally, for these candidate edges we check if the well-separated pair contains witnesses by issuing lens queries.

\subparagraph*{Well-Separated Pair Decomposition.}
For two disjoint point sets $A$ and $B$ and a separation factor $s \in \mathbb R_{>0}$, we say that the pair $\{A, B\}$ is \emph{$s$-well-separated} if $D_2(A)$ and $D_2(B)$ have radius at most $\frac{1}{s}\dist(A,B)$.
We say that $\{A, B\}$ \emph{contains} the points $p$ and $q$ if we have $p \in A$ and $q \in B$ or $q \in A$ and $p \in B$.
The following fact is immediate by the definition.

\begin{fact}[\cite{Smid18WSPD}]\label{fact:wsdp-pair-sep}
    Points $a \in A$ and $b \in B$ contained by an $s$-well-separated pair $\{A, B\}$ have
    \[\dist(A,B) \le d_2(a,b) \le \left(1 + \frac{4}{s}\right) \dist(A,B).\]
\end{fact}

An $s$-\emph{well-separated pair decomposition} (WSPD) for a set $S$ of points, as introduced by \cite{callahanDecompositionMultidimensionalPoint1995}, is a sequence of $s$-well-separated pairs $\{A_1, B_1\}, \dots, \{A_m, B_m\}$ 
such that
(i) for each pair $\{A_i, B_i\}$ holds $A_i,B_i\subseteq S$ and $A_i \cap B_i = \emptyset$, and
(ii) every pair of distinct points $p,q \in S$ is contained by exactly one well-separated pair. 
For any $s > 0$, we can compute a WSPD of~$S\subseteq \mathbb{R}^2$  consisting of  $m = O(s^2 n)$ pairs in time $O(n \log n + s^2 n )$  using a fair split tree \cite{callahan1995PHD, callahanDecompositionMultidimensionalPoint1995}.
Throughout this paper, we use separation factor $s = 16$.

A known property is that, when iterating over the smaller set of every pair, we consider a near linear number of points, provided the WSPD was constructed with a fair split tree~\cite{alewijnseComputingGreedySpanner2015, callahan1995PHD}. 

\begin{fact}[\cite{alewijnseComputingGreedySpanner2015, callahan1995PHD}]\label{fact:smaller-side-of-ws-pair}
    For a WSPD $\{A_1, B_1\}, \dots, \{A_m, B_m\}$ constructed from a fair split tree of a set of $n$ points $S$ we have \[\sum_{i=1}^m\min\left(|A_i|, |B_i|\right) = O(n\log n).\]
\end{fact}

\subparagraph*{Compatible Well-Separated Pairs.}
A well-separated pair $\{A, B\}$ can contain long witnesses against only a small number of candidate edges of $\bar E$.
Since we reuse the following results in later sections, we state them for any $k \ge 3$ and any $d_\rho$, where the candidate edges $E$, the family of box-coverings, and the reduced set $\bar E$ are taken with respect to $d_\rho$. 
Note that we still build the WSPD under the $L_2$ distance:
its combinatorial properties do not depend on the distance, and any $d_\rho$ differs from $d_2$ by a factor of at most $\sqrt 2$ (see \autoref{fact:lp-vs-l2}).

\begin{definition}[Compatible]\label{def:compatible}
    For any $d_\rho$, a well-separated pair $\{A, B\}$ and an edge $\edge{p}{q}$ with $p, q \in S$ are \emph{compatible} if we have
    \begin{enumerate}
        \item $\frac{1}{\sqrt 2} \dist(A, B) < d_\rho(p, q) < 5 \sqrt 2 \dist(A, B)$, and
        \item the distance $d_\rho$ of $p$ or $q$ to the center of $D_2(A)$ or $D_2(B)$ is less than $k \cdot d_\rho(p,q)$.
    \end{enumerate}
    Let $\bar E(A, B) \subseteq \bar E$ be the set of all edges $pq\in \bar E$ compatible with~$\{A, B\}$.
\end{definition}

\begin{restatable}[$^\ast$]{lemmastar}{lemmaWalkImpliesCompatible}\label{lemma:walk-implies-compatible}
    For any $d_\rho$, let $\wit{a}{b}$ be a long hop of $G_r(S)$ with $r = d_\rho(p,q)$ such that $a$ is reached from $p$ with at most $k-1$ hops.
    Then the edge $\edge{p}{q}$ is compatible with every well-separated pair $\{A, B\}$ that contains $a,b$.
\end{restatable}
\begin{proof}
Combining \Cref{fact:wsdp-pair-sep,fact:lp-vs-l2} gives $\frac{1}{\sqrt 2}\dist(A, B) \le d_\rho(a,b) \le \frac{5\sqrt 2}{4}\dist(A, B)$   for $s = 16$.
Since $\wit{a}{b}$ is a long hop, we have $\frac{1}{4} r < d_\rho(a,b) < r$.
Combining both yields $\frac{1}{\sqrt 2}\dist(A, B) < r < 5\sqrt 2\,\dist(A, B)$, \ie the first condition.

W.l.o.g. we assume that $a \in A$.
Since $a$ is reached from $p$ with at most $k-1$ hops, we have $d_\rho(p,a) < (k-1) r$.
The radius of $D_2(A)$ is at most $\frac{1}{s}\dist(A, B) < \frac{\sqrt 2}{16} r$, hence by \autoref{fact:lp-vs-l2} $d_\rho(a,c) \le \sqrt 2\, d_2(a,c) < \frac{1}{8} r$, where  $c$ is the center of $D_2(A)$.
Thus, $d_\rho(p,c) \le d_\rho(p,a) + d_\rho(a,c) < k r$, \ie the second condition.
\end{proof}

Recall from \autoref{subsec:box-coverings} that the candidate edges $E$ are partitioned into length classes such that $E_j$ contains edges of length in $[r_j, 2r_j)$ and $r_{j+1} \ge 2 r_j$,
the boxes of the box-covering~$\mathcal C_j$ have side length $\frac{r_j}{4}$, 
and that $\bar E$ contains at most one edge of $E_j$ per pair of boxes of $\mathcal C_j$.

Using this structure, we show that the edges in $\bar E(A, B)$ lie in only a constant number of length classes, each containing only $O(k^2)$ of them.  Hence, $|\bar E(A, B)| = O(k^2)$. 

\begin{restatable}[$^\ast$]{lemmastar}{lemmaFewCandidatesPerPair}\label{lemma:few-candidates-per-pair}
    For any $d_\rho$ and any well-separated pair $\{A, B\}$, the set $\bar E(A, B)$ has size $O(k^2)$ and can be computed in time $O(k^2 \log n)$.
\end{restatable}
\begin{proof}
Let $E_j$ be a class containing an edge $\edge{p}{q} \in \bar E(A, B)$.
Since $d_\rho(p,q) \in [r_j, 2r_j)$ we have
$\frac{1}{2 \sqrt 2} \dist(A, B) < r_j < 5 \sqrt 2 \dist(A, B)$.
Let $J$ be the set of indices $j$ such that $r_j$ satisfies this condition.
Due to the doubling length of classes, we have $|J| \le 5$, \ie the compatible edges of the well-separated pair lie in $O(1)$ length classes.

Let $\bar E_j(A, B) := \bar E(A, B) \cap E_j$ be the set of candidate edges of the length class $E_j$.
We show that $\bar E_j(A, B)$ has size $O(k^2)$ for every $j \in J$.
Let $\edge{p}{q} \in \bar E_j(A, B)$ be a candidate edge.
Since $\{A, B\}$ is compatible with $\edge{p}{q}$ the distance of $p$ or $q$ to the center of $D_2(A)$ or $D_2(B)$ is less than $k \cdot d_\rho(p,q) < 2k r_j$.
Let $\mathcal C_j(A)$ denote the set of boxes within distance $k2r_j$ to the center of $D_2(A)$.
Define $\mathcal C_j(B)$ analogously.
Since the boxes have side length $\frac{r_j}{4}$, we have $|\mathcal C_j(A)| = O(k^2)$ and $|\mathcal C_j(B)| = O(k^2)$.
The edge $\edge{p}{q} \in \bar E_j(A, B)$ has at least one endpoint in a box $C \in \mathcal C_j(A) \cup \mathcal C_j(B)$.
The other endpoint lies in one of the $O(1)$ boxes within distance $2r_j$ to $C$.
Thus, in the length class $E_j$ there can only be $O(k^2)$ shortest edges compatible with $\{A, B\}$, \ie we have $|\bar E_j(A,B)| = O(k^2)$.
Since $|J| = O(1)$, we have $|\bar E(A, B)| = O(k^2)$.

To compute $\bar E(A, B)$, for every class $j \in J$ we build the set $\hat E_j(A,B)$ consisting of the shortest candidate edges having an endpoint in a box of $\mathcal C_j(A)$ or $\mathcal C_j(B)$.
By the above arguments, we have $|\hat E_j(A,B)| = O(k^2)$.
We can look up these boxes in time $O(k^2 \log n)$ by \autoref{lemma:box-covering}, \eg by probing with a grid of $O(k^2)$ points with spacing $\frac{r_j}{4}$.
We find the shortest candidate edge for a given pair of boxes in time $O(\log n)$ by \autoref{lemma:box-covering-family}.
We have $\bar E_j(A, B) \subseteq \hat E_j(A, B)$.
We test every edge of $\bigcup_{j \in J} \hat E_j(A, B)$ for compatibility with $\{A, B\}$ in constant time per edge, using the centers and radii of $D_2(A)$ and $D_2(B)$.
This yields $\bar E(A, B)$.
\end{proof}

\begin{figure}
    \centering
    \includegraphics{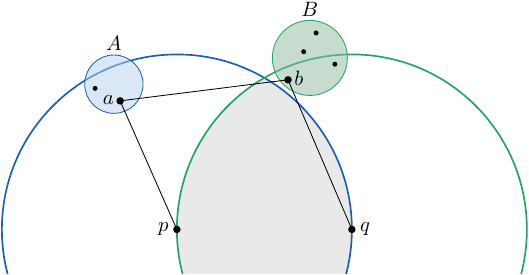}
    \caption{Points $a$ and $b$ of a witness walk lie in a compatible well-separated pair $\{A,B\}$.}
    \label{fig:long-witness}
\end{figure}

\subparagraph*{Finding Witnesses of Candidate Edges.}
Let $\{A, B\}$ be a well-separated pair and $\bar E(A, B)$ be the set of compatible edges we computed by \autoref{lemma:few-candidates-per-pair}.
Let $a \in A \cup B$ be a point and $\edge{p}{q} \in \bar E(A, B)$ be a candidate edge with $r = d_2(p, q)$.
We check if there is a point $b \in S$ such that $\wit{a}{b}$ is a witness against $\edge{p}{q}$, see~\autoref{fig:long-witness}.

First, we check in time $O(1)$ if $d_2(a, p) < r$, \ie if $a$ is within reach of $p$. 
Additionally, we check if $d_2(a, q) < r\sqrt{3}$, since otherwise $a$ cannot be part of any witness against $\edge{p}{q}$ by \autoref{corollary:witness-distance}.
If these conditions hold, we search for a point $b \in S$ in the lens $D_2(a, r) \cap D_2(q, r)$.
Clearly if such a $b$ exists, $pabq$ is a walk in $G_r(S)$, \ie $\wit{a}{b}$ is a witness against $\edge{p}{q}$.
By \autoref{lemma:lens-query} with $\alpha = \frac{\sqrt{3}}{2}$ (since  $d_2(a,q) < r \sqrt{3}$), searching for $b$ takes time $O(\log^2 n)$ with $O(n \log n)$ preprocessing.
If no such $b$ exists, we repeat this procedure with reversed roles for $p$ and $q$.

It suffices to apply the above procedure to every point of either $A$ or $B$. 
Hence, we iterate over the smaller set of $\{A, B\}$ and every edge in $\bar E(A, B)$.
By \autoref{lemma:few-candidates-per-pair} we have $|\bar E(A, B)| = O(1)$ for constant $k$ and get the following lemma.
\begin{lemma}\label{lemma:check-pair-contains-witness}
    For a well-separated pair $\{A, B\}$ we can find a witness against every edge of $\bar E(A, B)$ that has a witness contained by $\{A, B\}$ in time $O(\min(|A|, |B|) \log^2 n)$ with $O(n \log n)$ preprocessing.
\end{lemma}
The sum of $\min(|A_i|, |B_i|)$ over all well-separated pairs is $O(n \log n)$ by \autoref{fact:smaller-side-of-ws-pair}.
Thus, applying the algorithm of \autoref{lemma:check-pair-contains-witness} to every well-separated pair requires time $O(n \log^3 n)$ overall.
Since every long witness against an edge of $\bar E$ is contained by a well-separated pair $\{A_i, B_i\}$ and the edge lies in $\bar E(A_i, B_i)$ by \autoref{lemma:walk-implies-compatible}, we have the following lemma.
\begin{lemma}\label{lemma:find-long-witness}
    We can identify the edges of $\bar E$ that have a long witness in time $O(n \log^3 n)$.
\end{lemma}

\subsection{Putting Things Together}\label{subsec:putting-together}
By \Cref{lemma:find-short-witness,lemma:find-long-witness}, we can identify all edges of $\bar E$ that have a witness in time $O(n \log^3 n)$.
The remaining edges are the edges of $\kRNG{3}(S)$.
\begin{theorem}\label{thm:3rng}
    For a set of $n$ points $S$ we can compute $\kRNG{3}(S)$ in time $O(n \log^3 n)$.
\end{theorem}

\newcommand{\secFrontier}{A Framework for $k \ge 3$}
\section{\secFrontier}\label{sec:frontier}
In this section we give a framework to compute $\kRNG{k}(S)$ for any $k \ge 3$ and any $d_\rho$.
\autoref{sec:linf} and \autoref{sec:krng} will provide a data structure used in the framework for the $L_\infty$ and Euclidean distance respectively.

Let $k \ge 3$ and $d_\rho$ be given.
To compute $\kRNG{k}(S)$ for distance $d_\rho$, our framework builds on the following natural approach.
Let $\edge{p}{q} \in \bar E$ be an edge of $\RNG(S)$ with length $r = d_\rho(p,q)$.
We will test whether $q$ lies in the \emph{hop ball} $U_{p,r}^k$, where for $t \ge 0$ the hop ball $U_{p,r}^t \subseteq S$ contains the points that can be reached from $p$ in $G_r(S)$ with at most $t$ hops.
Exactly if $q$ does not lie in this hop ball, we have $\edge{p}{q} \in \kRNG{k}(S)$.
In the Euclidean case, a breadth-first search from $p$ in $G_r(S)$ would compute $U_{p,r}^k$ in time $O(n \log n)$~\cite{cabelloShortestPathsIntersection2015}.
This would require $O(n^2 \log n)$ time over all $O(n)$ candidate edges.
Instead, our framework achieves subquadratic bounds by using the techniques of \autoref{sec:3rng}, \ie that short hops can be found with few grid-based tests and that long hops have a corresponding well-separated pair of the WSPD.
Instead of computing the hop balls explicitly, we compute small subsets of them, called frontier sets, which suffice for this test.

\subparagraph*{Frontier Sets.}
For a set $S' \subseteq S$ let $N_r(S') = S \cap \bigcup_{s \in S'} D_\rho(s, r)$ be $S'$ together with its neighbors in $G_r(S)$.
Hence, for any $t \ge 1$ we have $U_{p,r}^t = N_r(U_{p,r}^{t-1})$.
For every $t \ge 0$ let the \emph{layer set} $V_{p,r}^t = U_{p,r}^t \setminus U_{p,r}^{t-1}$ be the set of points that are reached from $p$ with $t$ hops but not with fewer, where $U_{p,r}^{-1} = \emptyset$ so that $V_{p,r}^0 = \{p\}$.

A subset $W_{p,r}^t \subseteq U_{p,r}^t$ suffices to find $V_{p,r}^{t+1}$ if $V_{p,r}^{t+1} \subseteq N_r(W_{p,r}^t)$, \ie every point of $V_{p,r}^{t+1}$ is reached with one hop from a point of $W_{p,r}^t$.
We refer to such a subset $W_{p,r}^t$ as a \emph{frontier set} of level $t$.
As $W_{p,r}^t \subseteq U_{p,r}^t$, a frontier set of level $t$ satisfies $V_{p,r}^{t+1} \subseteq N_r(W_{p,r}^t) \subseteq U_{p,r}^{t+1}$.
Given any edge $\edge{p}{q} \in \bar E$ and its frontier sets $W_{p,r}^0, \dots, W_{p,r}^{k-1}$ we can test if $\edge{p}{q} \notin \kRNG{k}(S)$ by checking if $q \in N_r(W_{p,r}^t)$ holds for some $t < k$.
This also allows constructing any intermediate graph $\kRNG{k'}(S)$ with $k' \le k$.
If the candidate edge $\edge{p}{q}$ is clear from context, we omit $r = d_\rho(p,q)$ and write $N(S')$, $U_p^t$, $V_p^t$, and $W_p^t$.

\subparagraph*{Setup.}
For every edge $\edge{p}{q} \in \bar E$ our algorithm will construct frontier sets in the order $W_p^1, \dots, W_p^{k-1}$.
To construct $W_p^t$ with $1 \le t \le k-1$, we use a hop oracle built on $W_p^{t-1}$.
\begin{definition}[Hop Oracle]\label{def:hop-oracle}
    For any $d_\rho$, let $W \subseteq S$ be a set of points and let $r > 0$ be a radius.
    A \emph{hop oracle} on $W$ is a data structure that in query time $T_q$
    \begin{itemize}
        \item decides for a given point $s \in S$ whether $s \in N_r(W)$,
        \item returns a point in $R \cap N_r(W)$ for a given axis-parallel half-open rectangle $R$ with side lengths at most $2r$ or reports that there is none, and
        \item returns a point in $D_\rho(s, r) \cap N_r(W)$ for a given point $s \in S$ or reports that there is none.
    \end{itemize}
\end{definition}

We denote by $T_b$ the build time per point of a hop oracle, \ie a hop oracle on $W$ is built in time $O(|W| \cdot T_b)$.
Both $T_q$ and $T_b$ depend on $d_\rho$, and \Cref{sec:linf,sec:krng} provide hop oracles for the $L_\infty$ and Euclidean distance, respectively.

For every edge $\edge{p}{q} \in \bar E$ with length $r = d_\rho(p,q)$, our algorithm uses an implicit uniform grid with origin $p$, consisting of half-open cells with side length $\frac{r}{4}$ as in \autoref{subsec:short-witnesses}.
For every cell $C$ its \emph{level}, denoted by $\lambda_p(C)$, is the smallest $t$ such that $C$ contains a point of the layer set $V_p^t$, or $\infty$ if no such $t$ exists.
Our algorithm discovers cells by increasing level and maintains the set $\mathcal C_p^t$ of cells discovered on level $t$ to handle each cell and pair on $O(1)$ levels.
We store the discovered cells with their level in a balanced binary tree.
We discover only $O(k^2)$ cells, since cells not intersecting $D_\rho(p, kr)$ are not reached with $k$ hops.
Two points sharing a cell have distance at most $\frac{r}{2} < r$ by \autoref{fact:lp-vs-l2}, hence they are at most one hop apart.%
\begin{observation}\label{obs:cell-levels}%
    The points of $S$ in a cell $C$ with level $\lambda_p(C) = \lambda$ lie in $V_p^\lambda \cup V_p^{\lambda+1}$.
\end{observation}
For a well-separated pair $\{A, B\}$ compatible with $\edge{p}{q}$, let $\mathcal C_p(A, B)$ be the set of cells that $D_2(A)$ or $D_2(B)$ intersects.
Since we use separation factor $s = 16$, the disks $D_2(A)$ and $D_2(B)$ have radius at most $\frac{1}{16}\dist(A, B)$.
As $\{A, B\}$ is compatible with $\edge{p}{q}$, we have $\dist(A, B) < \sqrt 2\, r$ by \autoref{def:compatible}, hence the radius is less than $\frac{\sqrt 2}{16} r < \frac{r}{8}$.%
\begin{observation}\label{obs:pair-cells}
    Every set $\mathcal C_p(A, B)$ contains at most eight grid cells.
\end{observation}
\subparagraph*{Computing Frontier Sets.}
The following algorithm computes the frontier sets $W_p^1, \dots, W_p^{k-1}$ for an edge $\edge{p}{q} \in \bar E$.
We set $\mathcal C_p^{-1} := \emptyset$, $\mathcal C_p^0 := \{C\}$, where $C$ is the cell containing $p$, and $W_p^{0}=\{p\}$.
Once, for every well-separated pair $\{A_i, B_i\}$ with $\edge{p}{q} \in \bar E(A_i, B_i)$, we compute the set $\mathcal C_p(A_i, B_i)$ and store the pair at its cells.

On level $t = 1, \dots, k-1$ we compute $W_p^t$ from $W_p^{t-1}$ in two steps.
\begin{enumerate}
    \item \emph{Short hops.}
    For each cell $C$ that has not been discovered and that is within distance $r$ of a cell of $\mathcal C_p^{t-2} \cup \mathcal C_p^{t-1}$ we query the hop oracle for a point in $C \cap N(W_p^{t-1})$ and insert the point into $W_p^t$ if it exists; in this case we add $C$ to $\mathcal C_p^t$.
    \item \emph{Long hops.}
    We consider every stored well-separated pair $\{A_i, B_i\}$ with $\mathcal C_p(A_i, B_i) \cap (\mathcal C_p^{t-1} \cup \mathcal C_p^t) \ne \emptyset$.
    For every point $s$ of the smaller of the two sets $A_i$ and $B_i$, we check if $s \in N(W_p^{t-1})$ by querying the hop oracle.
    If this holds we insert $s$ into $W_p^t$.
    Additionally, we query the hop oracle for a point in $D_\rho(s, r) \cap N(W_p^{t-1})$ and insert the point into $W_p^t$ if it exists.
\end{enumerate}

\newcommand{\frontierfigurebody}{%
  \centering
  \includegraphics{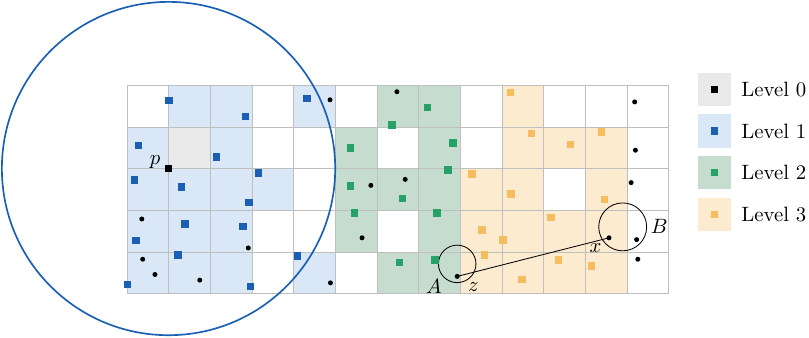}%
}
\begin{figure}[t]
  \frontierfigurebody
  \caption{Frontier sets shown for $k=4$ under the Euclidean distance. %
  Point $z$ is necessary to ensure $x \in N(W_p^2)$ and only discovered in the long hops step.
  }
  \label{fig:frontier}
\end{figure}

\autoref{fig:frontier} illustrates why both steps are needed. The point inserted for a cell of level $t$ reaches every point of the next level within a short hop of that cell,
but a point $x$ that is reached only by a long hop may lie farther than $r$ from all these points. The long hops step covers such a hop through the well-separated pair that
contains its endpoints.

\begin{restatable}[$^\ast$]{lemmastar}{lemmaFrontierCorrect}\label{lemma:frontier-correct}
    For every candidate edge $\edge{p}{q} \in \bar E$ and every level $0 \le t \le k-1$ we have
    \begin{enumerate}[(i)]
        \item $\mathcal C_p^t$ is the set of cells $C$ with $\lambda_p(C) = t$, and
        \item $W_p^t$ is a frontier set of level $t$.
    \end{enumerate}
\end{restatable}
\begin{proof}
    For $t = 0$ the claim holds, since the cell of $p$ is the only cell of level $0$, and the layer set $V_p^1$ lies in $N(\{p\})$ by definition.
    We show the claim by induction for $1 \le t \le k-1$.

    \proofsubparagraph{(i)}
    Let $C$ be a cell with $\lambda_p(C) = t$, let $z \in C \cap V_p^t$ and let $z' \in V_p^{t-1}$ be a point with $d_\rho(z,z') < r$.
    Let $C'$ be the cell containing $z'$.
    By \autoref{obs:cell-levels} the cell $C'$ has level $t-2$ or $t-1$, and $C$ is within distance $r$ of $C'$.
    By the induction hypothesis (i), we have $C' \in \mathcal C_p^{t-2} \cup \mathcal C_p^{t-1}$ and $C$ has not been discovered.
    Hence, we query for a point in $C \cap N(W_p^{t-1})$, and we find one since we have $z \in V_p^t \subseteq N(W_p^{t-1})$ by the induction hypothesis (ii), thus $C \in \mathcal C_p^t$.
    Conversely, if we add a cell $C$ to $\mathcal C_p^t$, then $C$ contains a point of $N(W_p^{t-1}) \subseteq U_p^t$, and since $C$ has not been discovered before, by the induction hypothesis (i) no point of $C$ lies in $U_p^{t-1}$, thus $\lambda_p(C) = t$.

    \proofsubparagraph{(ii)}
    Every point that we insert into $W_p^t$ lies in $N(W_p^{t-1})$, and we have $N(W_p^{t-1}) \subseteq N(U_p^{t-1}) = U_p^t$ by the induction hypothesis (ii), hence $W_p^t \subseteq U_p^t$.
    It remains to show $V_p^{t+1} \subseteq N(W_p^t)$.
    Let $x \in V_p^{t+1}$, let $z \in V_p^t$ be a point with $d_\rho(x,z) < r$, and let $C$ be the cell containing $z$.
    We show $x \in N(W_p^t)$ separately for a short and a long hop $\wit{x}{z}$.

    If $d_\rho(x, z) \le \frac{1}{4}r$, \ie the hop is short, then every point $w \in C$ has $d_\rho(x,w) \le d_\rho(x,z) + d_\rho(z,w) \le \frac{3}{4}r < r$, since the side length of the grid cell is $\frac{r}{4}$ and hence $d_\rho(z,w) \le d_1(z,w) \le \frac{1}{2}r$.
    As $x \notin U_p^t$, the cell $C$ contains no point of $U_p^{t-1}$, hence its level is $t$ and $C \in \mathcal C_p^t$ by (i).
    When we added $C$ to $\mathcal C_p^t$, we inserted some $y \in C$ into $W_p^t$, so $x \in N(W_p^t)$ as $d_\rho(x,y) < r$.

    If $d_\rho(x, z) > \frac{1}{4}r$, \ie the hop is long, then we have $\edge{p}{q} \in \bar E(A_i, B_i)$ for the well-separated pair $\{A_i, B_i\}$ containing $x$ and $z$ by \autoref{lemma:walk-implies-compatible}, since $z$ is reached from $p$ with $t \le k-1$ hops.
    
    Hence, we stored the pair at the cells of $\mathcal C_p(A_i, B_i)$, and $C \in \mathcal C_p(A_i, B_i)$, as the disk $D_2(A_i)$ or $D_2(B_i)$ that contains $z$ intersects $C$.
    By \autoref{obs:cell-levels} we have $\lambda_p(C) \in \{t-1, t\}$, so $C \in \mathcal C_p^{t-1} \cup \mathcal C_p^t$ by (i) for the levels $t-1$ and $t$.
    Thus, we considered the pair on level $t$ and enumerated the smaller set of $\{A_i, B_i\}$.
    If $z$ is in the smaller set, then we inserted $z$ into $W_p^t$, since $z \in V_p^t \subseteq N(W_p^{t-1})$, and $x \in N(W_p^t)$ follows.
    See \autoref{fig:frontier}.
    Otherwise, $x$ lies in the smaller set, and we queried for a point in $D_\rho(x, r) \cap N(W_p^{t-1})$.
    Such a point has to exist since $z \in D_\rho(x, r) \cap V_p^t$ and $V_p^t \subseteq N(W_p^{t-1})$, thus we inserted a point $y \in U_p^t$ with $d_\rho(x,y) < r$ into $W_p^t$ and $x \in N(W_p^t)$ follows.
\end{proof}

\noindent Hence, $W_p^1, \dots, W_p^{k-1}$ are frontier sets.
It remains to bound the size and the running time.
\begin{restatable}[$^\ast$]{lemmastar}{lemmaFrontierTime}\label{lemma:frontier-time}
    The frontier sets $W_p^1, \dots, W_p^{k-1}$ of all candidate edges $\edge{p}{q} \in \bar E$ have total size $O(k^2 n \log n)$, and we compute them in total time $O(k^2 n \log n (\log n + T_q + T_b))$.
\end{restatable}
\begin{proof}
    For every candidate edge $\edge{p}{q} \in \bar E$, we initially compute the sets $\mathcal C_p(A_i, B_i)$ of the pairs with $\edge{p}{q} \in \bar E(A_i, B_i)$ and store the pairs at their cells. Since $\sum_i |\bar E(A_i, B_i)| = O(k^2 n)$ and by \autoref{obs:pair-cells} this takes $O(k^2 n \log n)$ time in total.
    
    Next, we bound the number of queries over all edges and levels.
    In the short hops step on level $t$, we charge a query for a cell $C$ to a cell of $\mathcal C_p^{t-2} \cup \mathcal C_p^{t-1}$ within distance $r$ of $C$.
    A cell of $\mathcal C_p^\lambda$ lies in this set only for $t \in \{\lambda+1, \lambda+2\}$, and it has $O(1)$ cells within distance $r$, so it is charged $O(1)$ times.
    As we discover $O(k^2)$ cells for each of the $O(n)$ edges, the short hops step issues $O(k^2 n)$ queries over all edges and levels.

    For the long hops step, we count the queries per well-separated pair $\{A_i, B_i\}$ and edge $\edge{p}{q} \in \bar E(A_i, B_i)$.
    On level $t$, we consider the pair only if a cell of $\mathcal C_p(A_i, B_i)$ lies in $\mathcal C_p^{t-1} \cup \mathcal C_p^t$, and then we issue $O(\min\{|A_i|, |B_i|\})$ queries for it.
    Every cell lies in $\mathcal C_p^{t-1} \cup \mathcal C_p^t$ for at most two values of $t$, so by \autoref{obs:pair-cells} we consider the pair on at most $16$ levels and issue $O(\min\{|A_i|, |B_i|\})$ queries for it and $\edge{p}{q}$ in total.
    Since $|\bar E(A_i, B_i)| = O(k^2)$ by \autoref{lemma:few-candidates-per-pair} and the total size of all smaller sets is $O(n \log n)$ by \autoref{fact:smaller-side-of-ws-pair}, we issue $O(k^2 n \log n)$ queries for long hops over all edges and levels.

    Every query inserts at most one point, so the frontier sets, and thus the sets on which we build hop oracles, have total size $O(k^2 n \log n)$.
    Every query takes time $T_q$, a hop oracle on a set $W$ is built in time $O(|W| \cdot T_b)$, and all other operations take $O(\log n)$ time per query or inserted point, so the total time is $O(k^2 n \log n (\log n + T_q + T_b))$.
\end{proof}

We summarize the framework in the following theorem, which requires a set of $O(n)$ candidate edges containing $k$-hRNG$(S)$ and a hop oracle.
\begin{restatable}[$^\ast$]{theoremstar}{theoremFrontier}\label{thm:frontier}
    For any $d_\rho$ and $k \ge 3$ and a given set of candidate edges $E$ with $|E| = O(n)$, if after  $T_{\mathrm{pre}}$ preprocessing time we can build a hop oracle with query time $T_q$ on any $W \subseteq S$ for any $r > 0$ in time $O(|W| \cdot T_b)$, then we can compute $\kRNG{k}(S)$ in time $O(T_{\mathrm{pre}} + k^2 n \log n (\log n + T_q + T_b))$.
\end{restatable}
\begin{proof}
    We compute $\bar E$ in time $O(n \log n)$ by \autoref{lemma:box-covering-family}, the WSPD of $S$ in time $O(n \log n)$, and the sets $\bar E(A_i, B_i)$ in time $O(k^2 n \log n)$ by \autoref{lemma:few-candidates-per-pair}.
    By \autoref{lemma:frontier-correct} and \autoref{lemma:frontier-time}, we compute the frontier sets $W_p^1, \dots, W_p^{k-1}$ of all $\edge{p}{q} \in \bar E$ in time $O(k^2 n \log n (\log n + T_q + T_b))$.
    Finally, $\edge{p}{q} \notin \kRNG{k}(S)$ exactly if $q \in N(W_p^t)$ for some $t < k$, which we test with hop oracles on $W_p^1, \dots, W_p^{k-1}$ within the same time bound by \autoref{lemma:frontier-time}.
\end{proof}
\begin{remark}\label{remark:hierarchy}
The framework can also compute the whole hierarchy of graphs $\kRNG{3}(S), \dots,\allowbreak{} \kRNG{k}(S)$ in the same time bound, since we have access to all intermediate frontier sets.
\end{remark}

\newcommand{\secLinf}{$L_\infty$ Distance}
\section{\secLinf}\label{sec:linf}
In this section we use the framework of \autoref{sec:frontier} to compute the $k$-hop relative neighborhood graph under $L_\infty$ distance, denoted by $\kRNG{k}_\infty(S)$, in time $O(k^2 n \log^2 n)$ for any $k \ge 3$.
We assume that the points $S \subseteq \mathbb R^2$ are in general position, \ie no pair of points shares their $x$- or $y$-coordinates and pairwise distances are unique.
    In general position we show $\RNG{}_\infty(S) \subseteq \DT_\infty(S)$, where
  $\RNG{}_\infty(S)$ denotes the relative neighborhood graph of $S$  under $L_\infty$ distance and
    $\DT_\infty(S)$ a Delaunay triangulation.
    Without distinct coordinates, $\RNG{}_\infty(S)$ may have quadratic size~\cite{katajainenRegionApproachComputing1988}, e.g., for two vertical columns of points.

\begin{lemma}\label{lemma:rng-in-dt-linf}
    Any edge $\edge{p}{q}$ of $\RNG{}_\infty(S)$ is also an edge of $\DT_\infty(S)$.
\end{lemma}
\begin{proof}
    Let $\edge{p}{q} \in \RNG{}_\infty(S)$, \ie the lune $D_\infty(p, d_\infty(p,q)) \cap D_\infty(q, d_\infty(p,q))$ is empty.
    The open square $D_\infty(\frac{p+q}{2}, \frac{d_\infty(p,q)}{2})$ has $p$ and $q$ on its boundary and lies in the lune, hence it is empty.
    Any other point on its boundary would share a coordinate with $p$ or $q$ or lie in the lune, which is excluded.
    Thus, $\edge{p}{q}$ is an edge of $\DT_\infty(S)$~\cite{shuteAnOnLognPlanesweep1991}.
\end{proof}
The Delaunay triangulation $\DT_\infty(S)$ is a plane graph of complexity $O(n)$ and can be computed in time $O(n \log n)$ \cite{shuteAnOnLognPlanesweep1991}.
Hence, $\DT_\infty(S)$ is a candidate set of size $O(n)$ for $\RNG{}_\infty(S)$, and it suffices to test every edge $\edge{p}{q}$ of $\DT_\infty(S)$ for emptiness of its lune.
Since the lune is an axis-parallel rectangle, a range tree on $S$ with fractional cascading answers such a query in time $O(\log n)$ after $O(n \log n)$ preprocessing~\cite{debergComputationalGeometryAlgorithms2008}.
Thus, we can compute $\RNG{}_\infty(S)$ in time $O(n \log n)$, matching~\cite{leeRelativeNeighborhoodGraphs1985, katajainenRegionApproachComputing1988}.
As in the Euclidean case, $\kRNG{(n-1)}_\infty(S)$ keeps exactly the edges accepted by Kruskal's algorithm, so it equals the minimum spanning tree $\mathrm{MST}_\infty(S)$ under $d_\infty$, and we have
\[\mathrm{MST}_\infty(S) = \kRNG{(n-1)}_\infty(S) \subseteq \dots \subseteq \kRNG{3}_\infty(S) \subseteq \RNG{}_\infty(S) \subseteq \DT_\infty(S).\]
\subparagraph*{A Hop Oracle for $L_\infty$.}
To compute $\kRNG{k}_\infty(S)$ we use the framework of \autoref{thm:frontier}, and provide a hop oracle as specified in \autoref{def:hop-oracle}.
For a set $W \subseteq S$ and $r > 0$, our hop oracle has to efficiently find points of $S$ in $\bigcup_{w \in W} D_\infty(w, r)$ which is a union of squares.
\begin{lemma}\label{lemma:union-query}
    For $d_\infty$, let $W \subseteq S$ be a set of points and $r > 0$.
    Using an existing 2d range tree on $S$, we can build a hop oracle on $W$ with query time $T_q = O(\log n)$ in time $O(|W| \cdot T_b)$ with $T_b =O(\log n)$.
\end{lemma}
\begin{proof}
    A hop oracle (\autoref{def:hop-oracle}) answers three types of queries.
    Queries with a disk $D_\infty(s, r)$ for a point $s \in S$ reduce to queries with a rectangle $R$, since $D_\infty(s, r)$ is an axis-parallel square.
    Hence, we only consider queries with a rectangle $R$ with side lengths at most $2r$ or deciding $s \in N_r(W)$ for a point $s \in S$.
    We first handle rectangles and afterward describe how we handle deciding $s \in N_r(W)$.

    We assume that the range tree on $S$ uses fractional cascading, hence allows finding the highest and lowest points in a query rectangle in time $O(\log n)$ \cite{debergComputationalGeometryAlgorithms2008}.
    Let $\Sigma = \bigcup_{w \in W} D_\infty(w,r)$ be the region where a point of $W$ is within distance $r$.
    The difficulty in finding a point of $S \cap \Sigma \cap R$, is that $\Sigma$ may have linear complexity, see \autoref{fig:linf-sigma}.
\begin{figure}
    \centering
    \includegraphics{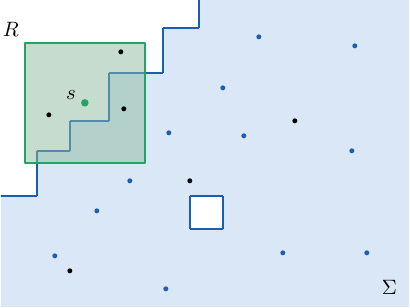}
    \caption{The union of squares $\Sigma$ (blue) and a query square $R = D_\infty(s,r)$ (green).}
    \label{fig:linf-sigma}
\end{figure}
    Naïvely decomposing $R \cap \Sigma$ into rectangle-queries to the range tree on $S$ would require $O(|W| \log n)$ time.

    Instead, we partition $R$ into rectangles induced by a static grid of side length $2r$.
    Since $R$ has side lengths at most $2r$, it intersects at most four grid cells.
    During construction of our data structure, for every grid cell $C$, we compute a data structure that allows us to find a point of $S \cap \Sigma \cap R'$ in time $O(\log n)$ for a given rectangle $R' \subseteq C$ as follows.

    Let $C$ be a grid cell and $W' = \{w \in W \mid D_\infty(w, r) \cap C \ne \emptyset \}$ be the points of $W$ whose squares intersect $C$.
    The square of a point of $W$ intersects at most four grid cells, as shown in \autoref{fig:staircase}.
    By shifting the grid such that no side of a square $D_\infty(w,r)$ with $w \in W$ lies on a grid line, every square of a point of $W'$ contains exactly one corner of $C$.
    We partition $W'$ into four sets $W'_1, \dots, W'_4$ according to this corner and let $\Sigma_i = \bigcup_{w \in W'_i} D_\infty(w,r)$ be the union of their squares.
    Given a query rectangle $R' \subseteq C$, we will search for a point of $S \cap \Sigma_i \cap R'$ for each of the four sets $W'_i$ separately.
    W.l.o.g\@. let $W'_1$ be the set of points whose squares intersect the lower left corner of $C$.
    Then $\Sigma_1 \cap C$ is a staircase anchored at the lower left corner of $C$, \ie the boundary of $\Sigma_1 \cap C$ consists of a sequence of horizontal and vertical segments that are monotone decreasing in $y$ coordinate and monotone increasing in $x$ coordinate.
    We partition $\Sigma_1 \cap C$ along the lines induced by the vertical segments of the staircase into steps.
    Let $Z_1, \dots, Z_m \subseteq C \cap \Sigma_1$ be these steps in order of increasing $x$ coordinates.

\begin{figure}
    \centering
    \hfill\includegraphics[page=1,valign=c]{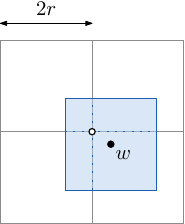}\hfill\includegraphics[page=2,valign=c]{figures/staircase.pdf}\hfill~\\
    \caption{Left: In a grid with side length $2r$, the ball $D_\infty(w, r)$ of any $w \in W$ intersects no more than four cells. For any such cell $C$, the rectangle $C \cap D_\infty(w,r)$ is anchored at one of the four corners of $C$. Right: Rectangles anchored at the lower left corner of $C$ form a staircase. To find a point of $S$ in the staircase, we issue a range query for the two orange regions respectively and one for the blue region. We find a point in the green region with a range maximum query.}
    \label{fig:staircase}
\end{figure}

    For a given query rectangle $R' \subseteq C$ the sequence of steps $Z_1, \dots, Z_m$ is partitioned into parts.
    A prefix $Z_1, \dots, Z_{j-1}$ and suffix $Z_{j'+1} \dots, Z_m$ of steps that are disjoint from $R'$ next to the subsequence $Z_{j}, \dots, Z_{j'}$ of steps intersecting $R'$ for some $1 \le j \le j' \le m$.
    We can identify the subsequence $Z_{j}, \dots, Z_{j'}$ by binary search.
    Observe that for $Z_j$ and $Z_{j'}$ the rectangle $R'$ may not cover the entire $x$-interval of the step, as shown in \autoref{fig:staircase}.
    We handle these steps by querying the range tree on $S$ with the rectangle $R' \cap Z_j$ and $R' \cap Z_{j'}$ respectively.
    The $x$-intervals of the remaining ``inner'' steps $Z_{j+1}, \dots, Z_{j'-1}$ are fully covered by $R'$, for these steps we must only filter according to $y$-coordinates.
    The inner steps can be further divided into two parts.
    A prefix $Z_{j+1}, \dots, Z_{j''}$ that have upper boundaries above $R'$ and a suffix $Z_{j''+1}, \dots, Z_{j'-1}$ of steps with upper boundaries inside $R'$ for some $j \le j'' \le j'$.
    Note that $\left(Z_{j+1} \cup \dots \cup Z_{j''}\right) \cap R'$ is a rectangle, which we query in the range tree on $S$.
    Any of the remaining steps $Z_{j''+1}, \dots, Z_{j'-1}$ only contain a point of $S$ in $R'$ if the highest point of $S$ lying in the step is contained by $R'$.
    Hence, during construction we identify the highest point of $S$ in every step $Z_1, \dots, Z_m$ using the range tree built on $S$, and denote these points by $\tau_1, \dots, \tau_{m'}$.
    We have $m' \le m$ since some steps may not contain a point of $S$.
    During construction, we build a priority search tree on $\tau_1, \dots, \tau_{m'}$ in linear time, since the points are ordered \cite{debergComputationalGeometryAlgorithms2008}.
    Later, to check if any of the steps $Z_{j''+1}, \dots, Z_{j'-1}$ contributes a point of $S \cap R'$, we perform a three sided query using the priority search tree.
    The query reports any point in the range in time $O(\log n)$.
    To summarize, the steps $Z_1, \dots, Z_m$ are partitioned into $O(1)$ parts. With $O(|W_1'|\log n)$ preprocessing time we handle every part in time $O(\log n)$.

    We handle the other three sets $W'_2, W'_3, W'_4$ analogously.
    Every point of $W$ contributes to at most four cells, thus the construction time is $O(|W| \log n)$ and the query time is $O(\log n)$.

    To decide if a point $s \in S$ is contained by $N_r(W)$, we must simply find the grid cell containing $s$. For every staircase of the cell we find the step that has a matching interval by binary search and check if the step contains $s$.
\end{proof}

\subparagraph{Computing $\kRNG{k}(S)$.} To compute $\kRNG{k}_\infty(S)$ for $k \ge 3$ we use the framework of \autoref{sec:frontier}.
We compute the candidate edges $E$ of $\RNG{}_\infty(S)$, which have size $O(n)$, in time $O(n \log n)$ as shown above.
After $T_{\mathrm{pre}} = O(n \log n)$ preprocessing, for building a range tree on $S$, we can build a hop oracle with build time per point $T_b = O(\log n)$ and query time $T_q = O(\log n)$.
Hence, \autoref{thm:frontier} shows the following theorem.
\begin{restatable}[$^\ast$]{theoremstar}{theoremLinf}\label{theorem:linf}
    For a set $S$ of $n$ points in the plane and $k \ge 3$ we can compute $\kRNG{k}_\infty(S)$ in time $O(k^2 n \log^2 n)$, \ie in time $O(n \log^2 n)$ for any constant $k$.
\end{restatable}

\begin{remark*}
    \Cref{theorem:linf} holds also for the $L_1$ distance, since the map $(x, y) \mapsto (x + y, x - y)$ transforms $L_1$ distances into $L_\infty$ distances~\cite{shuteAnOnLognPlanesweep1991}.
    Here, general position requires that no two points lie on a common line with slope $\pm 1$.
\end{remark*}

\newcommand{\secKRng}{Euclidean $\kRNG{k}$ in $O(k^2 n^{3/2} \log^{O(1)} n)$ Expected Time}
\section{\secKRng}\label{sec:krng}
In this section we use the framework of \autoref{sec:frontier} to compute the Euclidean $\kRNG{k}(S)$ for $k \ge 3$ in $O(k^2 n^{3/2} \log^{O(1)} n)$ expected time.
The key challenge is the hop oracle: 
unlike under $L_\infty$, its queries cannot be decomposed into few rectangles,
and, unlike for $k = 3$, its queries involve arbitrarily thin lenses. So, we build it on partition trees.

\begin{figure}
    \centering
    \includegraphics{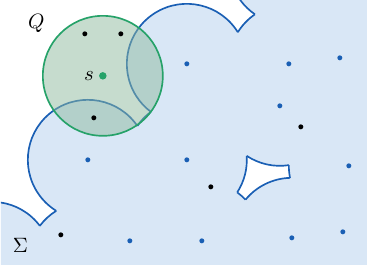}
    \caption{The union of disks $\Sigma$ (blue) and a query disk $Q = D_2(s,r)$ (green).}
    \label{fig:euclid-sigma}
\end{figure}

\subparagraph*{A Euclidean Hop Oracle.}
Recall from \autoref{def:hop-oracle} that a hop oracle answers three types of queries on $N_r(W)$ for a set $W \subseteq S$ and a radius $r > 0$.
Under the Euclidean distance, we have $N_r(W) = S \cap \Sigma$ for the disks $\Sigma = \bigcup_{w \in W} D_2(w, r)$, and each query asks for points of $S$ in $\Sigma$ (see \autoref{fig:euclid-sigma}).

To test $s \in \Sigma$, we simply query the Voronoi diagram of~$W$ for the nearest neighbor of~$s$ in time $O(\log |W|)$.
We therefore compute the Voronoi diagram of $W$ in time $O(|W| \log |W|)$~\cite{debergComputationalGeometryAlgorithms2008}.

The other two queries ask for a point of $S$ in $Q \cap \Sigma$, where the range $Q$ is a rectangle or a disk $D_2(s, r)$ with $s \in S$.
For a disk $Q$, the set $Q \cap \Sigma$ may consist of $\Theta(|W|)$ arbitrarily thin lenses, so \autoref{lemma:lens-query} does not apply.
Instead, we build the partition tree $\mathcal P$ of Matoušek and Patáková~\cite{matousekMultilevelPolynomialPartitions2015} on $S$ and mark the nodes having regions lying in~$\Sigma$.
Their partition tree~$\mathcal P$ is originally constructed for range counting, for our purpose we modify it slightly such that it has the following properties.
\begin{itemize}
    \item Every node $v$ of $\mathcal P$ represents a region $\sigma(v) \subseteq \mathbb R^2$. We denote the set of points of $S$ that are stored in the subtree of $v$ by $S(v) \subseteq S$, which lies in $\sigma(v)$.
    \item The root $v$ has $S(v) = S$, and the children of a node $v$ partition $S(v)$.
    \item A leaf represents a single point $s \in S$ and has $\sigma(v) = \{s\}$.
    \item Every node $v$ stores a point $s(v) \in S(v)$, %
    which serves as the answer when a query can be answered with any point of $\Sigma$ in the subtree of $v$.
\end{itemize}
In~\cite{matousekMultilevelPolynomialPartitions2015}, a node $v$ with $|S(v)| = O(1)$ has no children and stores its points $S(v)$ in a list.
Moreover, the exceptional points of a node, which lie in none of its children, are stored at the node itself.
The query tests the points stored at a node one by one.
We instead store each such point $x$ as a leaf child $v$ of its node with $\sigma(v) = \{x\}$. 
These modifications change neither the size of $\mathcal P$ nor its query time. 
\begin{citedlemma}[{\cite[Theorem~1.2]{matousekMultilevelPolynomialPartitions2015}}]\label{lemma:semialgebraic}
    For every constant $\varepsilon > 0$ there is a constant $B$ such that we can build in $O(n^{1+\varepsilon})$ expected time a partition tree $\mathcal P$ on $S$ of size $O(n)$ for range counting, whose query procedure takes time $T_{\mathcal P} = O(\sqrt n \log^B n)$ for a range $Q$ with $O(1)$ complexity.
\end{citedlemma}
For a range $Q$, we briefly describe this query procedure of \cite{matousekMultilevelPolynomialPartitions2015}, which matches the standard query procedure of partition trees~\cite{agarwalGeometricRangeSearching1999,matousekEfficientPartitionTrees1991}.
It starts at the root, and for every child $u$ of a visited node, it skips $u$ if $\sigma(u) \cap Q = \emptyset$, reports $u$ if $\sigma(u) \subseteq Q$, and visits $u$ otherwise.
Following the terminology of range trees, 
we call the nodes $u$ reported by the query the \emph{canonical nodes} of~$Q$, 
and their sets $S(u)$, the \emph{canonical subsets} of~$Q$, partition $S \cap Q$.
    In contrast to the $O(\log^2 n)$ canonical subsets of a rectangle in the 2d range tree for $L_\infty$ (\autoref{sec:linf}), a range $Q$ can have up to $O(T_{\mathcal P}) = O(\sqrt n \log^B n)$ canonical subsets in $\mathcal P$, %
    which dominates the query time of our Euclidean hop oracle.

To prepare $\mathcal P$ for queries that ask for points of $S$ in $Q \cap \Sigma$,  
we mark the canonical nodes of every disk $D_2(w, r)$ with $w \in W$ as \emph{covered}, and every ancestor of a covered node sets $s(v)$ to a point of $S(v) \cap \Sigma$.
A query with $Q$ then returns  $s(u)$ for a canonical node $u$ of $Q$ that is covered or lies above or below a covered node.
The following lemma makes this precise.

\begin{restatable}[$^\ast$]{lemmastar}{lemmaMarking}\label{lemma:marking}
    Let $W \subseteq S$ be a set of points, $r > 0$ and $\Sigma = \bigcup_{w \in W} D_2(w, r)$.
    After marking nodes of $\mathcal P$ in time $O(|W| \cdot T_{\mathcal P})$, we can return a point of $S \cap Q \cap \Sigma$ or report that there is none in time~$O(T_{\mathcal P})$ for a range $Q$ with $O(1)$ complexity.
\end{restatable}
\begin{proof}
At a high level we mark the nodes of $\mathcal P$ such that $\Sigma$ is covered by marked nodes.
Later given a query range $Q$ it suffices to check if any marked node, or any descendant, lies in $Q$.
We first show how we mark nodes and consider answering queries afterward.
\proofsubparagraph{Marking.}
For every $w \in W$ we query with $D_2(w,r)$ in $\mathcal P$ and mark every canonical node of $D_2(w, r)$ as \emph{covered}.
When the query returns from a visited node $v$ that has a covered descendant, we mark $v$ as \emph{having a covered descendant} and set $s(v) := s(u)$, where $u$ is this descendant.
See \autoref{fig:marking}.
This ensures $s(v) \in S(v) \cap \Sigma$.
A query with $D_2(w,r)$ examines $O(T_{\mathcal P})$ nodes, and we mark every examined node in constant time.
Hence, for all $w \in W$ we mark the nodes in total time $O(|W| \cdot T_{\mathcal P})$.
Since the canonical subsets of $D_2(w,r)$ partition $S \cap D_2(w,r)$, we ensured that a point $x \in S$ lies in $\Sigma$ exactly if the path from the root to the leaf of $x$ contains a covered node.
\begin{figure}
    \centering
    \includegraphics{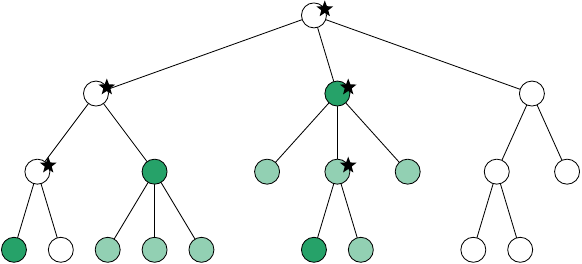}
    \caption{Partition tree $\mathcal P$. Dark green nodes are marked as covered. Points of their light green subtrees also lie in $\Sigma$. Starred nodes have a covered descendant.}\label{fig:marking}
\end{figure}
\proofsubparagraph{Query.}
For a given range $Q$ we query in $\mathcal P$ with $Q$ using the standard query algorithm with the following modifications.
If we encounter a node $u$ such that $\sigma(u) \subseteq Q$ and that additionally is covered or has a covered descendant, we stop the query and return $s(u)$, which lies in $S(u) \cap \Sigma \subseteq Q \cap \Sigma$. See \autoref{fig:marking}. 
When we traverse into the subtree of a covered node $v$, it suffices to find any node $u$ in this subtree with $\sigma(u) \subseteq Q$.
We stop the query and return $s(u)$ for the first such node.
Since $\sigma(v) \subseteq \Sigma$, all points of $S(v)$ lie in $\Sigma$, hence $s(u) \in S(u) \subseteq \Sigma \cap Q$.

If a node $u$ with $\sigma(u) \subseteq Q$ is not covered and has neither a covered ancestor nor a covered descendant, then no path from the root to a leaf through $u$ contains a covered node, hence $S(u) \cap \Sigma = \emptyset$.
Since the canonical subsets of $Q$ partition $S \cap Q$, we report that there is no point if this procedure did not return any point.
To every step of the query algorithm of \autoref{lemma:semialgebraic} we only added a constant number of operations, hence our query algorithm requires time $O(T_{\mathcal P})$.
\end{proof}
Thus, we can answer queries with a rectangle or a disk $D_2(s,r)$ for $s \in S$ in time $O(T_{\mathcal P})$.
\medskip

This handles all three query types of a hop oracle, which shows the following lemma.
\begin{lemma}\label{lemma:euclidean-hop-oracle}
    For $d_2$, let $W \subseteq S$ be a set of points and $r > 0$.
    Using the tree $\mathcal P$ of \autoref{lemma:semialgebraic}, we can build a hop oracle on $W$ with query time $T_q$ in time $O(|W| \cdot T_b)$ with $T_q = T_b = O(T_{\mathcal P}) = O(\sqrt n \log^B n)$ for a constant $B$.
\end{lemma}

\subparagraph{Computing $\kRNG{k}(S)$.} 
As preprocessing, we compute the candidate edges $E$ (\autoref{sec:candidates}), which \autoref{thm:frontier} reduces to $\bar E$, and build the tree $\mathcal P$ of \autoref{lemma:semialgebraic} for a constant $\varepsilon < \frac{1}{2}$ in $O(n^{1+\varepsilon})$ expected time. 
Since the framework requires only one hop oracle at a time, we build~$\mathcal P$ only once and share it among all hop oracles.
For this, we clear the $O(|W| \cdot T_{\mathcal P})$~marks of a hop oracle on $W$ before building the next one, in time $O(|W| \cdot T_{\mathcal P})$. 
By \autoref{thm:frontier} with the hop oracles of \autoref{lemma:euclidean-hop-oracle}, %
we compute $\kRNG{k}(S)$ for $k\ge 3$ in total time~$O(k^2 n^{3/2} \log^{B+1} n)$.
This shows the following theorem.
\begin{theorem}\label{thm:krng}
    For a set $S$ of $n$ points in the plane and $k \ge 3$ we can compute $\kRNG{k}(S)$ in expected time $O(k^2 n^{3/2} \log^{O(1)} n)$.
\end{theorem}
Note that only the preprocessing, in particular the construction of the partition tree $\mathcal P$, is randomized, requiring  $O(n^{1+\varepsilon})$ expected time for a constant $\varepsilon > 0$.
The total time is dominated by the queries, requiring $O(k^2 n^{3/2} \log^{O(1)} n)$ deterministic time.

\section{Conclusion}
For planar Euclidean point sets, we can construct the $3$-hop relative neighborhood graph in $O(n \log^3 n)$ time. Already for four hops, the best spread-independent bound we obtain is $O(n^{3/2}\log^{O(1)} n)$ expected time.
The natural next question is: Can the Euclidean $4$-hop graph be constructed in $O(n \log^{O(1)} n)$ time?

\subparagraph*{Computing the Entire Hierarchy.}
Our framework computes all levels from $3$ through $k$ within the time bound for level $k$ (\autoref{remark:hierarchy}). As \autoref{fig:intro} illustrates, the entire hierarchy can be encoded by labeling each edge $pq$ of $\mathrm{RNG}(S)$ with the minimum number of hops in a path from $p$ to $q$ whose edges are all strictly shorter than $pq$. We assign the label $\infty$ if no
such path exists. Can all $O(n)$ labels be computed in near-linear time?

\bibliography{references}

\section*{AI Statement}
The technical results of this paper were derived with assistance of the large language model Claude (Anthropic). 
The authors reviewed and verified all statements and proofs in full and take responsibility for their correctness.

\end{document}